\documentclass[11pt,a4paper]{article}
\usepackage[margin=2.6cm]{geometry}
\usepackage{amsmath,amssymb}
\usepackage{mathtools}
\usepackage[T1]{fontenc}
\usepackage{lmodern}
\usepackage{cite}
\usepackage{tikz}
\usepackage{flafter}
\usepackage{needspace}
\usetikzlibrary{arrows.meta,calc}
\usepackage[british]{babel}
\usepackage{microtype}
\usepackage{xcolor}
\usepackage{booktabs}
\usepackage[colorlinks=true,linkcolor=blue!45!black,citecolor=blue!45!black,urlcolor=blue!45!black]{hyperref}
\numberwithin{equation}{section}
\hypersetup{bookmarksdepth=3}
\definecolor{cutblue}{RGB}{36,92,145}
\definecolor{cutteal}{RGB}{24,119,111}
\definecolor{cutpurple}{RGB}{115,73,141}
\definecolor{cutrust}{RGB}{167,79,43}
\newcommand{\eps}{\epsilon}
\newcommand{\Disc}{\operatorname{Disc}}
\newcommand{\hF}{{}_2F_1}
\newcommand{\M}{\mathcal{M}}
\newcommand{\dd}{\mathrm{d}}

\newcommand{\preprintnumber}{}
\title{\bfseries A note on one-loop MHV diagrams}
\author{\bfseries Andreas Brandhuber and Gabriele Travaglini}
\hypersetup{pdftitle={A note on one-loop MHV diagrams},
 pdfauthor={Andreas Brandhuber and Gabriele Travaglini}}

\makeatletter
\newcommand{\affiliation}[1]{\gdef\paper@affiliation{#1}}
\newcommand{\paper@emails}{}
\newcommand{\emailAdd}[1]{\g@addto@macro\paper@emails{\href{mailto:#1}{\texttt{#1}}\par}}
\newcommand{\emails}[1]{\gdef\paper@emails{\texttt{#1}}}
\newcommand{\paperheader}{%
 \begin{flushright}\small\preprintnumber\end{flushright}
 \vspace*{8mm}
 \begin{center}
  {\LARGE\@title\par}\vspace{9mm}
  {\large\@author\par}\vspace{6mm}
  {\itshape\paper@affiliation\par}\vspace{5mm}
  {\small\paper@emails}
 \end{center}\vspace{10mm}}
\makeatother
\affiliation{Centre for Theoretical Physics and Astronomy,\\
 Department of Physics and Astronomy,\\
 Queen Mary University of London, Mile End Road,\\
 London E1 4NS, United Kingdom}
\emails{\{a.brandhuber, g.travaglini\}@qmul.ac.uk}
\renewenvironment{abstract}{\par{\centering\textbf{Abstract}\par}\medskip\noindent\ignorespaces}{\par}

\begin{document}

\begin{titlepage}
\begin{flushright}
	QMUL-PH-26-47
\end{flushright}
\paperheader
\begin{abstract}
We revisit the reference-spinor independence of one-loop MHV diagrams. In our original calculation of the one-loop MHV amplitudes of $\mathcal N=4$ super Yang--Mills from MHV diagrams we chose the spinor $|\eta]$ separately for each box function, although the MHV rules require a common choice for all diagrams. The result was correct, and in this note we explain why. We first prove that the sum of one-loop MHV diagrams in massless planar $\mathcal N=1,2,4$ super Yang--Mills is independent of $|\eta]$ before integration. We apply a complex shift of the loop momentum to the first variation of the sum with respect to $|\eta]$, choosing the shift so that the MHV vertices are unchanged at the original value of the spinor. At each pole the loop opens into a tree, and we show that the sum of the diagrams needed to complete the tree-level MHV expansion has vanishing first variation, so that the residue vanishes by the reference independence of the tree amplitude. We then prove that, for a common generic choice of $|\eta]$, the four dispersion integrals associated with each two-mass easy box function add up to that box before expanding in the dimensional regulator. We do so by reconstructing the box from its discontinuity in the dispersion variable.
\end{abstract}
\vfill
\end{titlepage}
\setcounter{page}{2}
\tableofcontents
\clearpage

\section{Introduction}

This note answers a question we left open in~\cite{BST} two decades ago. In the MHV diagram construction of Cachazo, Svr\v{c}ek and Witten (CSW)~\cite{CSW}, tree-level maximally helicity violating (MHV) amplitudes are continued off shell, by assigning the holomorphic spinor $L|\eta]$ to an internal momentum $L$, and joined by scalar propagators. Individual diagrams depend on the reference spinor $|\eta]$, while their sum is the tree amplitude~\cite{CSW,EFKtree}. In~\cite{BST} the construction was extended to one loop: joining two MHV vertices and integrating over the loop momentum reproduces the one-loop MHV amplitudes of $\mathcal N=4$ super Yang--Mills~\cite{BDDK}, and the same method gives the MHV amplitudes in $\mathcal N=1,2$ SYM~\cite{BBSTN1,QR} and the cut-constructible part in pure Yang--Mills~\cite{BBSTN0}.

The calculation of~\cite{BST} separates the loop measure into a two-particle phase-space measure and a dispersion integral. After the spinor algebra, each MHV diagram contributes to several two-mass easy box functions, and each box receives four contributions, from its $s$, $t$, $P^2$ and $Q^2$ cuts. The four dispersion integrals become much simpler if we choose the square spinor of one of the two massless corners of the box, $|\eta]=|p]$ or $|\eta]=|q]$. This is what we did, separately for each box, and we obtained the correct amplitude even though the CSW prescription requires a common reference spinor for all diagrams. In~\cite{BST} the freedom to choose $\eta$ box by box was distinguished from the reference independence of the complete amplitude and checked numerically, and the check was extended to the unexpanded box function in~\cite{BST2}, but an explanation was never given. The four contributions to one box were also grouped in momentum twistor space in~\cite{BMS}, which obtained the scalar box integrand and a term identified there as parity odd. Here we evaluate the four dispersion integrals with the dimensional regulator retained, and prove that they add up to the box function for any common reference spinor.

Since the question is one about reference independence, we find it natural to begin with the more general question of why the complete sum of one-loop MHV diagrams is independent of $\eta$ at all. Reference independence of the integrated amplitudes was established in~\cite{BST2} using the Feynman Tree Theorem~\cite{FeynmanTree1,FeynmanTree2}, and for planar $\mathcal N=4$ SYM it also follows before integration from the equivalence of the MHV diagram expansion with the recursive loop integrand~\cite{ABCT,Bullimore}. Here we give a direct proof before integration, for $\mathcal N=1,2,4$, in the spirit of the BCFW recursion~\cite{BCFW}. We take the first variation of the sum of diagrams with respect to the reference spinor, and choose a complex shift of the loop momentum which leaves the MHV vertices unchanged at the original value of the spinor. The variation then becomes a rational function of the shift parameter, with poles only where a loop propagator goes on shell. At such a pole the loop opens into a tree, and the residue is the reference variation of a sum of tree-level MHV diagrams. This sum would be the complete tree-level MHV expansion, which is reference independent, were it not for the diagrams in which the two legs produced by the cut attach to the same MHV vertex~\cite{BST2}. In $\mathcal N=4$ these missing diagrams vanish in the forward limit, while in $\mathcal N=1,2$ they are singular in this limit~\cite{CH,Benincasa}, but we prove that the reference variation of their sum vanishes. Since all residues vanish and the variation decays at infinity, the variation vanishes identically.

Reference independence of the complete sum does not settle our original question, since it allows cancellations between different groups of diagrams, whereas the choice made in~\cite{BST} concerns the four contributions to a single box. For a generic reference spinor, all four invariants of the box vary during each dispersion integral. We show that the four cut contributions are the discontinuity of a single box function in the common dispersion variable, and that a subtracted dispersion relation reconstructs the box at the point where its kinematics no longer depend on $\eta$. The result holds before expanding in the dimensional regulator, and explains why the choices made in~\cite{BST} gave the correct answer.

The rest of the paper is organised as follows. In Section~\ref{sec:generic} we prove the reference independence of the one-loop MHV diagram expansion before integration. In Section~\ref{sec:box} we turn to the box functions, recall the four dispersion integrals of~\cite{BST,BST2}, compute the discontinuity of the box in the dispersion variable, and reconstruct the box from it. Appendix~\ref{app:truncatedstates} contains the proof that the reference variation of the diagrams missing from the opened loop vanishes, and Appendix~\ref{app:details} the Feynman-parameter representation of the two-mass easy box function and the normalisation of its cuts.

\section{Reference-spinor independence}\label{sec:generic}

We consider a planar one-loop superamplitude with $n$ external legs in a fixed colour ordering, in massless $\mathcal N=1,2,4$ SYM. For $\mathcal N=4$ we use the Nair form of the MHV vertices~\cite{Nair}, and for $\mathcal N=1,2$ the two on-shell superfields $\Phi$ and $\Psi$ of~\cite{EHP}. We label the loop momentum in the same way in every diagram: the loop propagator separating the external legs $p_{i-1}$ and $p_i$ carries the momentum
\begin{equation}\label{eq:CSWspinors}
 L_i\coloneqq L-K_i,\qquad K_i\coloneqq p_1+\cdots+p_{i-1},
\end{equation}
and the CSW prescription assigns to it the holomorphic spinor $|L_i\rangle_{\rm CSW}\coloneqq L_i|\eta]$. With this labelling, the sum of all one-loop MHV diagrams is, before integration, a single rational function of $L$,
\begin{equation}\label{eq:CSWsum}
 \mathcal A^{(1)}_{\rm CSW}(L;\eta)\coloneqq\sum_{\{\Gamma\}}\mathcal C_\Gamma(L;\eta),
\end{equation}
where $\{\Gamma\}$ is the set of one-loop MHV diagrams, $\mathcal C_\Gamma$ is the contribution of the diagram $\Gamma$, and the loop measure, the coupling constants, the colour factor and the delta function of momentum conservation are omitted. Each diagram depends on the reference spinor through the CSW spinors of its loop propagators and of its tree attachments. We want to show that this dependence cancels in the sum at fixed $L$, which is a stronger statement than the reference independence of the integrated amplitude.

To this end we vary the reference spinor, keeping $L$ and the external momenta fixed. Choose a generic $|\eta_0]$ and a direction $|\delta\eta]$, and write
\begin{equation}\label{eq:referencevariation}
 |\eta(t)]\coloneqq|\eta_0]+t|\delta\eta] .
\end{equation}
We denote the first variation by $\delta_\eta$ and wish to show that it vanishes. Explicitly,
\begin{equation}\label{eq:directionalderivative}
 \delta_\eta\mathcal A^{(1)}_{\rm CSW}(L;\eta)\coloneqq
 \left.\frac{\dd}{\dd t}\mathcal A^{(1)}_{\rm CSW}(L;\eta(t))\right|_{t=0}
 =\delta\eta^{\dot\alpha}
 \left.\frac{\partial\mathcal A^{(1)}_{\rm CSW}(L;\eta)}
 {\partial\eta^{\dot\alpha}}\right|_{\eta=\eta_0}.
\end{equation}
Since $|\eta_0]$ and $|\delta\eta]$ are arbitrary, the vanishing of~\eqref{eq:directionalderivative} for all of them is the same as reference independence.

The idea of the proof is to apply the complex-shift argument of~\cite{BCFW} to the variation~\eqref{eq:directionalderivative}, with the loop momentum playing the role of the shifted momentum. Since the MHV vertices depend on the loop momentum only through the spinors $L_i|\eta_0]$ at $t=0$, we can leave all the vertices unchanged by shifting $L$ along a null vector $v$ satisfying $v|\eta_0]=0$, and hence we take
\begin{equation}\label{eq:loopshift}
 L(\zeta)\coloneqq L+\zeta v,\qquad
 v\coloneqq|\rho\rangle[\eta_0|,
\end{equation}
with $|\rho\rangle$ an arbitrary spinor, whose normalisation can be absorbed into $\zeta$. With this choice
\begin{equation}\label{eq:fixedCSW}
 (L-K_i+\zeta v)|\eta_0]=(L-K_i)|\eta_0]\qquad\text{for all }\zeta,
\end{equation}
and the tree attachments, whose momenta depend only on the external data, do not change either, so that at $t=0$ the shift acts only on the loop propagators. We keep $v$ fixed while varying $t$, since we want to change the CSW prescription and not the kinematics. For $t\neq0$ the vertices do depend on $\zeta$, because $v|\eta(t)]\neq0$, but only their first variation in $t$ will be needed. We then define
\begin{equation}\label{eq:variationintegrand}
 \mathcal V(\zeta)\coloneqq\left.\frac{\dd}{\dd t}
 \mathcal A^{(1)}_{\rm CSW}(L+\zeta v;\eta(t))\right|_{t=0},
\end{equation}
where the derivative with respect to $t$ is taken first, at fixed $\zeta$. This is a rational function of $\zeta$, and its value at $\zeta=0$ is the variation~\eqref{eq:directionalderivative}. We will show that $\mathcal V(\zeta)$ vanishes identically, in four steps:
\begin{enumerate}
\setlength{\itemsep}{4pt}
\setlength{\parsep}{0pt}
\item[{\bfseries 1.}] \emph{The form of $\mathcal V$.}
Since $v$ is null, the inverse loop propagators are linear in $\zeta$, while at $t=0$ the vertices do not depend on $\zeta$ at all. The first variation of a vertex is linear in $\zeta$, and so $\mathcal V(\zeta)$ is a sum of terms with numerators linear in $\zeta$ and denominators given by products of inverse loop propagators. In particular, its only possible finite poles are the points where a loop propagator goes on shell.
\item[{\bfseries 2.}] \emph{The residues vanish.}
At such a pole the loop opens into a tree with two additional legs, and the residue of $\mathcal V$ is the reference variation of a sum of tree-level MHV diagrams. This sum is the complete tree-level MHV expansion, which is reference independent, up to a few missing diagrams, in which both additional legs attach to the same vertex. We show that the variation of the missing diagrams vanishes too, so that every residue of $\mathcal V$ is zero.
\item[{\bfseries 3.}] \emph{$\mathcal V$ vanishes at infinity.}
We also have to exclude a polynomial contribution to $\mathcal V(\zeta)$. Every diagram has at least two loop propagators, each of which supplies one inverse power of $\zeta$, while the numerator of its variation is at most linear, so that $\mathcal V(\zeta)=O(\zeta^{-1})$.
\item[{\bfseries 4.}] \emph{Conclusion.}
A rational function with no finite poles which vanishes at infinity is zero. Hence $\mathcal V(\zeta)\equiv0$, and in particular $\mathcal V(0)=0$, which is the statement we are after.
\end{enumerate}
The tree-level input to step~2 is the reference independence of the complete MHV expansion at tree level~\cite{CSW,EFKtree}; the one step specific to the loop, the vanishing of the variation of the missing diagrams, is proved in Appendix~\ref{app:truncatedstates}. We now go through the four steps in turn.

\subsection{The variation as a rational function}\label{sec:shift}

Since $v$ is null, the inverse loop propagators are linear in $\zeta$,
\begin{equation}\label{eq:loopdenominators}
 d_i(\zeta)\coloneqq(L_i+\zeta v)^2=d_i+\zeta b_i,\qquad
 d_i\coloneqq L_i^2,\qquad b_i\coloneqq2v\cdot L_i,
\end{equation}
and the $i^{\rm th}$ line goes on shell at
\begin{equation}\label{eq:cutmomentum}
 \zeta_i\coloneqq-\frac{d_i}{b_i},\qquad
 \widehat L_i\coloneqq L_i+\zeta_iv,\qquad \widehat L_i^2=0 .
\end{equation}
For generic $L$ and $|\rho\rangle$ the $b_i$ are nonzero and the poles are distinct. Since $v$ is fixed, neither the $\zeta_i$ nor the $\widehat L_i$ depend on $t$. With our common labelling of the loop momentum, line $i$ gives the same pole $\zeta_i$ in every diagram in which it occurs.

Next we write a diagram as
\begin{equation}\label{eq:diagramstructure}
 \mathcal C_\Gamma=\frac{N_\Gamma}{S_\Gamma\,\prod_{j=1}^{m}d_j},
\end{equation}
where the product runs over its $m$ loop propagators, $S_\Gamma$ is the product of the Parke--Taylor denominators of all its vertices, and $N_\Gamma$ contains the vertex numerators, the state sum and the propagators of the tree attachments. For instance, if an external leg $a$ is adjacent to line $j$ at a vertex, $S_\Gamma$ contains the bracket $\langle a|L_j|\eta]$. The zeros of such brackets give the spurious poles of the individual diagrams. At $t=0$, both $N_\Gamma$ and $S_\Gamma$ are independent of $\zeta$ by~\eqref{eq:fixedCSW}. Differentiating with respect to $t$ brings down the first variations of the CSW spinors, which by~\eqref{eq:referencevariation} and~\eqref{eq:loopshift} are
\begin{equation}\label{eq:varspinor}
 \left.\frac{\dd}{\dd t}(L_j+\zeta v)|\eta(t)]\right|_{t=0}
 = L_j|\delta\eta]+\zeta|\rho\rangle[\eta_0\,\delta\eta],
\end{equation}
and are linear in $\zeta$. The derivative acts on one spinor at a time, leaving all the others at their $\zeta$-independent values, so the variation of each diagram has the form
\begin{equation}\label{eq:variationfalloff}
 \left.\partial_t\mathcal C_\Gamma\right|_{t=0}
 =\frac{A_\Gamma+\zeta B_\Gamma}{S_\Gamma^2\,\prod_{j=1}^{m}d_j(\zeta)},
\end{equation}
where $A_\Gamma$, $B_\Gamma$ and $S_\Gamma$ do not depend on $\zeta$. In particular, if a bracket such as $\langle a|L_j|\eta_0]$ is nonzero at $\zeta=0$, it remains so for all $\zeta$, since the shift adds $\zeta\langle a\rho\rangle[\eta_0\,\eta_0]=0$ to it. Thus for generic $L$ and $|\eta_0]$ the only possible finite poles of $\mathcal V(\zeta)=\sum_\Gamma\partial_t\mathcal C_\Gamma|_{t=0}$ are the zeros $\zeta_i$ of the $d_i(\zeta)$, as claimed in step~1.

\subsection{Opening the loop}\label{sec:openedproof}

\begin{figure}[htbp]
\centering
\begin{tikzpicture}[x=1cm,y=1cm,line width=.7pt,
  vert/.style={circle,draw=cutteal,fill=cutteal!8,minimum size=6mm,inner sep=1pt,font=\small},
  every node/.style={font=\small}]
 \node[vert] (v1) at (0,1.1) {$V_1$};
 \node[vert] (v2) at (-1.1,-.55) {$V_2$};
 \node[vert] (v3) at (1.1,-.55) {$V_3$};
 \draw (v1)--(v2) (v1)--(v3);
 \draw[cutrust,line width=1.1pt] (v2)--(v3);
 \draw[cutrust,densely dashed,line width=.9pt] (0,-1.05)--(0,-.05);
 \node[below] at (0,-1.02) {$d_i=L_i^2$};
 \draw (v1)--(-.35,1.65) (v1)--(.35,1.65);
 \draw (v2)--(-1.7,-.25) (v2)--(-1.65,-.95) node[left] {$p_n$};
 \draw (v3)--(1.7,-.25) (v3)--(1.65,-.95) node[right] {$p_1$};
 \draw[-{Stealth[length=2.2mm]},line width=.8pt] (2.0,.3)--(3.2,.3);
 \node[above,align=center] at (2.6,.4) {cancel $d_i$\\set $\widehat L_i^2=0$};
 \node[vert] (w2) at (4.2,.3) {$V_2$};
 \node[vert] (w1) at (5.8,.3) {$V_1$};
 \node[vert] (w3) at (7.4,.3) {$V_3$};
 \draw (w2)--(w1)--(w3);
 \draw[cutrust,line width=1.1pt] (3.6,.3)--(w2) (w3)--(8,.3);
 \node[below,cutrust] at (3.75,.15) {$\widehat L_i$};
 \node[below,cutrust] at (7.9,.15) {$-\widehat L_i$};
 \draw (w2)--(3.95,.95) node[above] {$p_n$} (w2)--(4.45,.95);
 \draw (w1)--(5.55,.95) (w1)--(6.05,.95);
 \draw (w3)--(7.15,.95) (w3)--(7.65,.95) node[above] {$p_1$};
 \node[below,align=center] at (5.8,-.6) {same external momenta\\same CSW reference spinor $\eta$};
\end{tikzpicture}
\caption{Opening propagator $i$ at $\zeta=\zeta_i$ turns a one-loop MHV diagram into a tree diagram with two additional legs of momenta $\widehat L_i$ and $-\widehat L_i$. We have cyclically relabelled the external legs so that the cut lies between $p_n$ and $p_1$, which in the tree are adjacent to $\widehat L_i$ and $-\widehat L_i$, respectively. The example shown has three vertices on the loop, but the same operation applies to any number of loop vertices and tree attachments. The tree-level MHV expansion of the amplitude with the two additional legs also contains the diagrams of Figure~\ref{fig:forwardcases}, which are not produced by opening a loop.}
\label{fig:opening}
\end{figure}
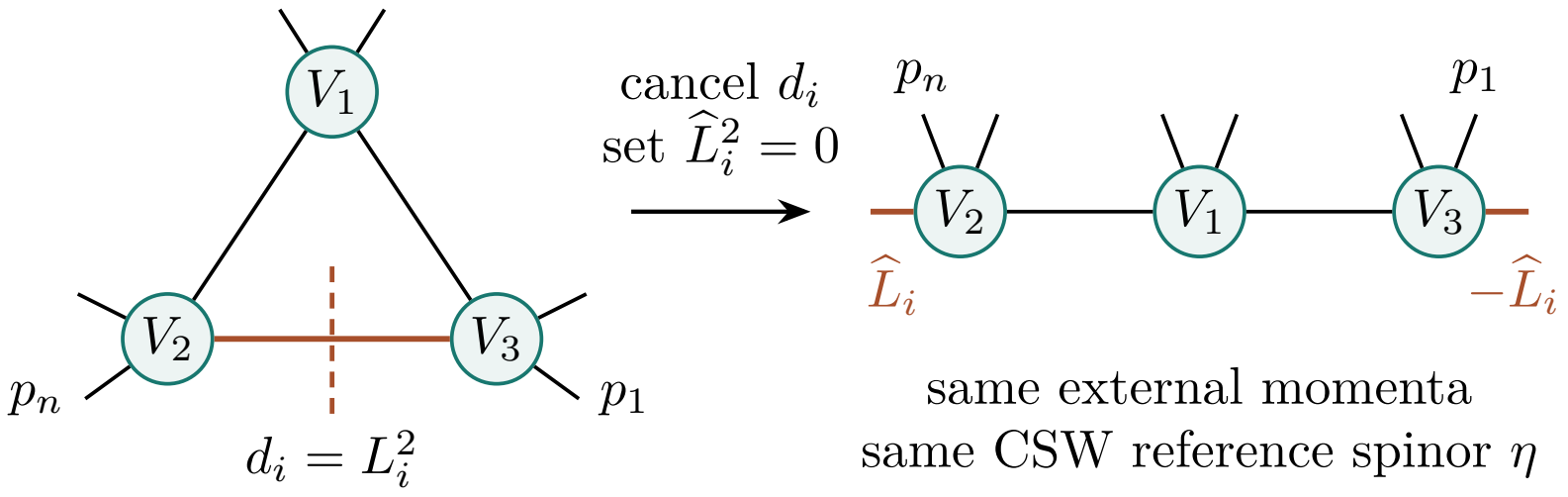

Consider now the pole at $\zeta=\zeta_i$. Since $d_i(\zeta)=b_i(\zeta-\zeta_i)$, the residue of $\mathcal A^{(1)}_{\rm CSW}(L+\zeta v;\eta)$ there is $\mathcal S_i/b_i$, with
\begin{equation}\label{eq:openedCSWless}
 \mathcal S_i(\widehat L_i;\eta)\coloneqq\left.d_i(\zeta)\,\mathcal A^{(1)}_{\rm CSW}(L+\zeta v;\eta)\right|_{\zeta=\zeta_i},
\end{equation}
to which only the diagrams containing the propagator $1/d_i(\zeta)$ contribute. In each of them the loop is cut at line $i$, which gives a tree diagram with two additional legs carrying the on-shell momenta $\widehat L_i$ and $-\widehat L_i$, as shown in Figure~\ref{fig:opening}. We call them the forward legs, and we call $\mathcal S_i$ the opened sum. The residue of the variation is then
\begin{equation}\label{eq:variationresidue}
 \mathop{\rm Res}_{\zeta=\zeta_i}\mathcal V(\zeta)
 =\frac1{b_i}\left.\frac{\dd}{\dd t}
   \mathcal S_i(\widehat L_i;\eta(t))\right|_{t=0},
\end{equation}
so that we have to show that the first reference variation of the opened sum vanishes at fixed cut momentum.

The tree-level fact we use is that the complete sum of tree-level MHV diagrams equals the tree amplitude~\cite{CSW,EFKtree},
\begin{equation}\label{eq:treeexpansion}
 \sum_{\{\Gamma\}}
 \mathcal C^{\rm tree}_\Gamma(p_1,\ldots,p_m;\eta)
 =A_m^{\rm tree}(p_1,\ldots,p_m),
\end{equation}
where $\{\Gamma\}$ is now the set of tree-level MHV diagrams, so that the dependence of the individual diagrams on $|\eta]$ cancels in the sum.

\begin{figure}[htbp]
\centering
\begin{tikzpicture}[x=.8cm,y=.8cm,line width=.7pt,
  vert/.style={circle,draw=cutteal,fill=cutteal!8,minimum size=5.6mm,inner sep=.5pt,font=\footnotesize},
  tree/.style={circle,draw=cutteal,fill=cutteal!5,minimum size=9mm,inner sep=.5pt,font=\footnotesize},
  every node/.style={font=\small}]
  \begin{scope}[shift={(0,0)}]
   \node[vert] (v) at (0,0) {$V$};
   \draw[cutrust] (-1.5,.65) node[left] {$\widehat L_i$} -- (v);
   \draw[cutrust] (-1.5,-.65) node[left] {$-\widehat L_i$} -- (v);
   \draw (v)--(1.3,.65) (v)--(1.3,0) (v)--(1.3,-.65);
   \node at (-.2,-1.55) {(a) regular};
  \end{scope}
  \begin{scope}[shift={(7.6,0)}]
   \node[vert] (v) at (-.4,0) {$V_3$};
   \node[tree] (t) at (1.4,0) {$D$};
   \draw[cutrust] (-1.9,.65) node[left] {$\widehat L_i$} -- (v);
   \draw[cutrust] (-1.9,-.65) node[left] {$-\widehat L_i$} -- (v);
   \draw (v)--node[above] {$P$}(t);
   \draw (t)--(2.4,.55) (t)--(2.4,-.55);
   \node at (.2,-1.55) {(b) soft, $P\to0$};
  \end{scope}
  \begin{scope}[shift={(0,-3.6)}]
   \node[vert] (v) at (-.4,0) {$V_4$};
   \node[tree] (t) at (1.4,0) {$D$};
   \draw[cutrust] (-1.9,.65) node[left] {$\widehat L_i$} -- (v);
   \draw[cutrust] (-1.9,-.65) node[left] {$-\widehat L_i$} -- (v);
   \draw (v)--node[above] {$P$}(t);
   \draw (v)--(-.4,-.85) node[below,inner sep=1pt] {$p_1$};
   \draw (t)--(2.4,.55) (t)--(2.4,-.55);
   \node at (.2,-1.55) {(c) external, $P\to-p_1$};
  \end{scope}
  \begin{scope}[shift={(7.6,-3.6)}]
   \node[vert] (v) at (-.4,0) {$V_4$};
   \node[tree] (t1) at (1.35,.7) {$D_2$};
   \node[tree] (t2) at (1.35,-.7) {$D_1$};
   \draw[cutrust] (-1.9,.65) node[left] {$\widehat L_i$} -- (v);
   \draw[cutrust] (-1.9,-.65) node[left] {$-\widehat L_i$} -- (v);
   \draw (v)--node[above,inner sep=1pt,yshift=2pt] {$R_2$}(t1);
   \draw (v)--node[below,inner sep=1pt] {$R_1$}(t2);
   \draw (t1)--(2.35,1.05) (t1)--(2.35,.35) (t2)--(2.35,-.35) (t2)--(2.35,-1.05);
   \node at (.2,-1.8) {(d) internal, $R_1+R_2\to0$};
  \end{scope}
\end{tikzpicture}
\caption{The diagrams missing from the opened sum. Here $V_3$ and $V_4$ denote three- and four-point MHV vertices. The forward legs $\widehat L_i$ and $-\widehat L_i$ meet at the same vertex, and joining them would make a tadpole; the blobs denote the remaining tree diagrams. In the regular attachment (a) no other denominator vanishes. In the soft attachment (b) the connecting propagator carries $P\to0$. In the external attachment (c) the forward legs sit on a four-point vertex together with the external leg $p_1$ adjacent to the cut, and $P\to-p_1$; the attachment to $p_n$ is the mirror image. In the internal attachment (d) the forward legs sit on a four-point vertex inserted on an internal line, which it splits into two lines $R_1$ and $R_2$ which become back to back.}
\label{fig:forwardcases}
\end{figure}
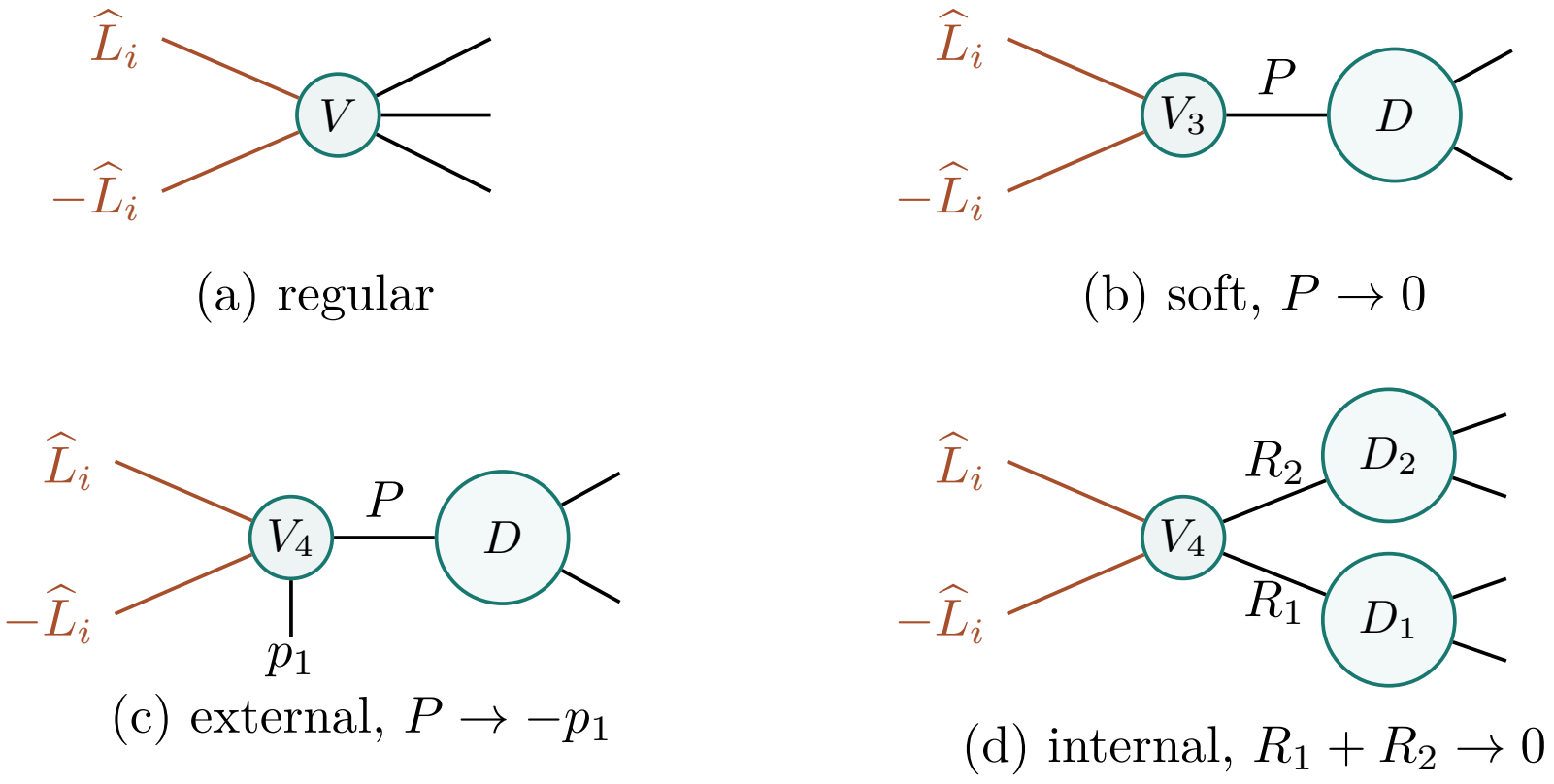

If the opened sum $\mathcal S_i$ were the complete MHV expansion of the tree amplitude with the two additional legs, its variation would vanish by~\eqref{eq:treeexpansion} and we would be done. This is not quite the case, since some tree diagrams are not produced by opening a loop. These are the diagrams in which the two additional legs attach to the same MHV vertex, since joining them would close a tadpole rather than a loop. We call them the missing diagrams, shown in Figure~\ref{fig:forwardcases}, and they first appeared in~\cite{BST2} in the context of the Feynman Tree Theorem. We call an attachment external when the forward legs sit on a four-point vertex whose other two legs are an external leg adjacent to the cut and an internal line, as in Figure~\ref{fig:forwardcases}(c), and internal when the other two legs are both internal lines, as in Figure~\ref{fig:forwardcases}(d).

We take the forward limit, in which the two additional legs become back to back, after summing over the states of the supermultiplet. In $\mathcal N=4$ all the missing diagrams then vanish, which is what was used in~\cite{BST2} and discussed in~\cite{Bullimore}. In $\mathcal N=1,2$ the attachments (b), (c) and (d) of Figure~\ref{fig:forwardcases} are singular in the forward limit: in (b) and (c) the connecting propagator diverges, while in (d) the bracket $\langle R_1R_2\rangle$ between the two internal lines vanishes. Singular terms of this kind are discussed in the amputated forward construction of Section~6.1 of~\cite{CH} and in the on-shell construction of Sections~4.3.3--4.4 and~4.6.1 of~\cite{Benincasa}.

To see what happens for $\mathcal N=1,2$ we regulate the forward limit, separating the two forward momenta by an on-shell deformation with parameter $\kappa$, as described in Appendix~\ref{app:regulatedtree}. The attachments (a) and (b) still vanish when the regulator is removed, whereas the external and internal attachments (c) and (d) do not. Each of the latter depends on $\eta$, but in their sum this dependence cancels up to terms which vanish with $\kappa$, leaving a pole in $\kappa$ and a finite term which are both independent of $\eta$, as summarised in Table~\ref{tab:missing}. The sum of the missing diagrams thus has no forward limit, but its first reference variation vanishes, which is all we need for our argument.

In Appendix~\ref{app:truncatedstates} we keep $\kappa$ fixed while varying $\eta$, and group the attachments so that this cancellation is explicit. The result is
\begin{equation}\label{eq:lessforwardidentity}
 \left.\delta_\eta\mathcal S_i(\widehat L_i;\eta)
       \right|_{\widehat L_i\,\mathrm{fixed}}=0,
 \qquad \mathcal N=1,2,4,
\end{equation}
which by~\eqref{eq:variationresidue} says that every residue of $\mathcal V$ vanishes, as claimed in step~2.

\begin{table}[htbp]
\centering
\begin{tabular}{lll}
\toprule
Diagram of Figure~\ref{fig:forwardcases} & $\mathcal N=4$ & $\mathcal N=1,2$\\
\midrule
(a) regular & vanishes & vanishes\\
(b) soft & vanishes & vanishes\\
(c) external & vanishes & pole in $\kappa$, independent of $\eta$\\
 & & finite term, dependent on $\eta$ beyond MHV\\
(d) internal & vanishes & finite term, dependent on $\eta$\\
\midrule
Sum & vanishes & pole in $\kappa$ and finite term, both independent of $\eta$\\
\bottomrule
\end{tabular}
\caption{The missing diagrams of Figure~\ref{fig:forwardcases} when the regulator $\kappa$ of the forward limit is removed. The entry for (c) refers to the attachments to $p_1$ and to $p_n$, and that for (d) to the attachments to all the internal lines of the remaining diagram separating $p_1$ from $p_n$.}
\label{tab:missing}
\end{table}

\subsection{Behaviour at infinity and conclusion}\label{app:directvariation}

By~\eqref{eq:variationfalloff}, the variation of a diagram with $m$ loop propagators behaves as $\zeta^{1-m}$ at large $\zeta$, and every non-vanishing diagram has at least two loop propagators. Hence
\begin{equation}\label{eq:Vfalloff}
 \mathcal V(\zeta)=O(\zeta^{-1})\qquad(\zeta\to\infty),
\end{equation}
which is step~3. This is where taking a first variation pays off: it costs at most one power of $\zeta$, whereas for a finite change of the reference spinor the counting would not be so simple.

Having no finite poles and vanishing at infinity, $\mathcal V(\zeta)$ is identically zero. Equivalently, by Cauchy's theorem,
\begin{equation}\label{eq:variationcauchy}
 \mathcal V(0)=-\sum_i\mathop{\rm Res}_{\zeta=\zeta_i}
       \frac{\mathcal V(\zeta)}{\zeta}
       -\mathop{\rm Res}_{\zeta=\infty}
       \frac{\mathcal V(\zeta)}{\zeta}=0,
\end{equation}
where the residues at the $\zeta_i$ vanish by~\eqref{eq:lessforwardidentity}, and the residue at infinity by~\eqref{eq:Vfalloff}. Since $|\eta_0]$ and $|\delta\eta]$ are arbitrary, we conclude that
\begin{equation}\label{eq:directindependence}
 \delta_\eta\mathcal A^{(1)}_{\rm CSW}(L;\eta)=0 .
\end{equation}
This is an equality of four-dimensional rational functions at fixed external and loop momenta, which holds for $\mathcal N=1,2,4$.

For external states in the $\mathcal N=1$ vector multiplet, the adjoint chiral contribution is the difference between the $\mathcal N=2$ and $\mathcal N=1$ contributions,
\begin{equation}\label{eq:chiralindependence}
 \mathcal A^{(1)}_{{\rm CSW},\chi}
 =\mathcal A^{(1)}_{{\rm CSW},2}
  -\mathcal A^{(1)}_{{\rm CSW},1},
\end{equation}
which is then also reference independent.

Since the forward cancellation of Appendix~\ref{app:truncatedstates} uses supersymmetry, our argument does not establish reference independence before integration for a gluon loop alone. For pure Yang--Mills, what is known is the covariance of the integrated cut-constructible contribution, established in~\cite{BST2}; the rational terms are missed by the massless MHV rules~\cite{BBSTN0,BSTZ,EFKloop}.

\paragraph{Integrated amplitudes.}
The two-particle cuts of the MHV sum are the physical ones: opening two lines gives two complete tree-level MHV expansions, with the usual state sum~\cite{BST2}. Reference independence also removes the spurious loop-momentum poles, since at a generic point on any proposed pole one can choose $\eta$ so that all spinor denominators are nonzero. For a generic null shift of $L$ we can choose $|\eta]$ to be the square spinor of the shift, so that for generic $L$ the full integrand falls off at least as $\zeta^{-2}$. Bubbles on massless external legs are not detected by cuts in channels of nonzero invariant mass, but the only invariant on which such a bubble could depend is $p_i^2=0$, so that its integral is scaleless and vanishes in dimensional regularisation. With the supersymmetric power counting of~\cite{BDDKcuts}, these cuts fix the integrated amplitude through $O(\eps^0)$ in a supersymmetry-preserving scheme with $D=4-2\eps$. The MHV cases were also obtained by direct calculation~\cite{BST,BBSTN1,QR}, as was the cut-constructible part in pure Yang--Mills~\cite{BBSTN0}.

\section{Reconstructing the box function}\label{sec:box}

We now return to the choice of reference spinor in the one-loop MHV calculation of~\cite{BST}. There the loop measure separates into a two-particle phase-space measure and a dispersion integral in a variable $z$. After the spinor algebra the phase-space integrand is a cut of a two-mass easy box, and each box receives four contributions, from the $s$, $t$, $P^2$ and $Q^2$ channels shown in Figure~\ref{fig:fourcuts}. For a generic $\eta$ all four invariants vary in each dispersion integral. We will show that the four dispersion integrals still add up to the box at the original kinematics,
\begin{equation}\label{eq:overview}
 \underbrace{\textcolor{cutblue}{\mathcal I_s(\eta)}}_{s\text{-cut}}
 +\underbrace{\textcolor{cutteal}{\mathcal I_t(\eta)}}_{t\text{-cut}}
 +\underbrace{\textcolor{cutpurple}{\mathcal I_{P^2}(\eta)}}_{P^2\text{-cut}}
 +\underbrace{\textcolor{cutrust}{\mathcal I_{Q^2}(\eta)}}_{Q^2\text{-cut}}
 =\underbrace{F(s,t,P^2,Q^2)}_{\text{one box function}} ,
\end{equation}
where $\mathcal I_k$ is the contribution of channel $k$, with the same $\eta$ in all four terms. The identity holds before expanding in $\eps$, both for a generic real null $\eta$ and, after combining the channels in pairs, for $\eta=p$ or $\eta=q$. This is what allowed us to choose $\eta$ separately for each box in~\cite{BST}. Our proof for a single box is independent of the argument of Section~\ref{sec:generic}, where we considered the complete integrand and allowed for cancellations between different groups of diagrams.

In all four cuts the massive corners are shifted as $P\to P-z\eta$, $Q\to Q+z\eta$, with $p$ and $q$ fixed. The idea is to apply the same shift to the box function itself, which we can then regard, as in a BCFW deformation, as a function of the complex variable $z$, in this case with branch cuts. We will show that its discontinuity in $z$ gives the four cuts of the MHV calculation, with their respective signs and ranges of integration. The dispersion integral then reconstructs the box at $z=0$, where the dependence on $\eta$ disappears.

\subsection{The MHV dispersion integrals}\label{sec:cuts}

\begin{figure}[htbp]
\centering
\begin{tikzpicture}[x=1cm,y=1cm,line width=.65pt,every node/.style={font=\small}]
 \foreach \xc/\lab/\col in {-5.1/s/cutblue,-1.7/t/cutteal,1.7/P^2/cutpurple,5.1/Q^2/cutrust}{
  \begin{scope}[shift={(\xc,0)}]
   \draw (-.65,.65)--(.65,.65)--(.65,-.65)--(-.65,-.65)--cycle;
   \draw (-.65,.65)--(-1.0,1.0) (.65,.65)--(1.0,1.0)
         (.65,-.65)--(1.0,-1.0) (-.65,-.65)--(-1.0,-1.0);
   \node[above left,inner sep=1pt] at (-1.0,1.0) {$P$};
   \node[above right,inner sep=1pt] at (1.0,1.0) {$p$};
   \node[below right,inner sep=1pt] at (1.0,-1.0) {$Q$};
   \node[below left,inner sep=1pt] at (-1.0,-1.0) {$q$};
   \node[text=\col] at (0,1.6) {$\lab$-cut};
  \end{scope}
 }
 \draw[cutblue,densely dashed,line width=1.05pt] (-6.15,0)--(-4.05,0);
 \draw[cutteal,densely dashed,line width=1.05pt] (-1.7,-1.05)--(-1.7,1.05);
 \draw[cutpurple,densely dashed,line width=1.05pt] (.65,.05)--(1.65,1.05);
 \draw[cutrust,densely dashed,line width=1.05pt] (5.15,-1.05)--(6.15,-.05);
 \foreach \xc/\lab/\col in {-5.1/s/cutblue,-1.7/t/cutteal,1.7/P^2/cutpurple,5.1/Q^2/cutrust}{
  \node[text=\col] at (\xc,-1.65) {$\mathcal I_{\lab}(\eta)$};
  \draw[\col,-{Stealth[length=1.8mm]},line width=.75pt]
     (\xc,-1.95)--(\xc*.28,-2.65);
 }
 \node[draw=cutteal,fill=cutteal!3,rounded corners=1pt,inner sep=5pt]
  at (0,-3.02) {$F(s,t,P^2,Q^2)$};
\end{tikzpicture}
\caption{The four two-particle cuts of a two-mass easy box, with massless corners $p$ and $q$; the dashed lines cross the cut propagators. Each contribution is followed by its dispersion integral, with the same $\eta$ throughout, and the four integrals together give the box function.}
\label{fig:fourcuts}
\end{figure}
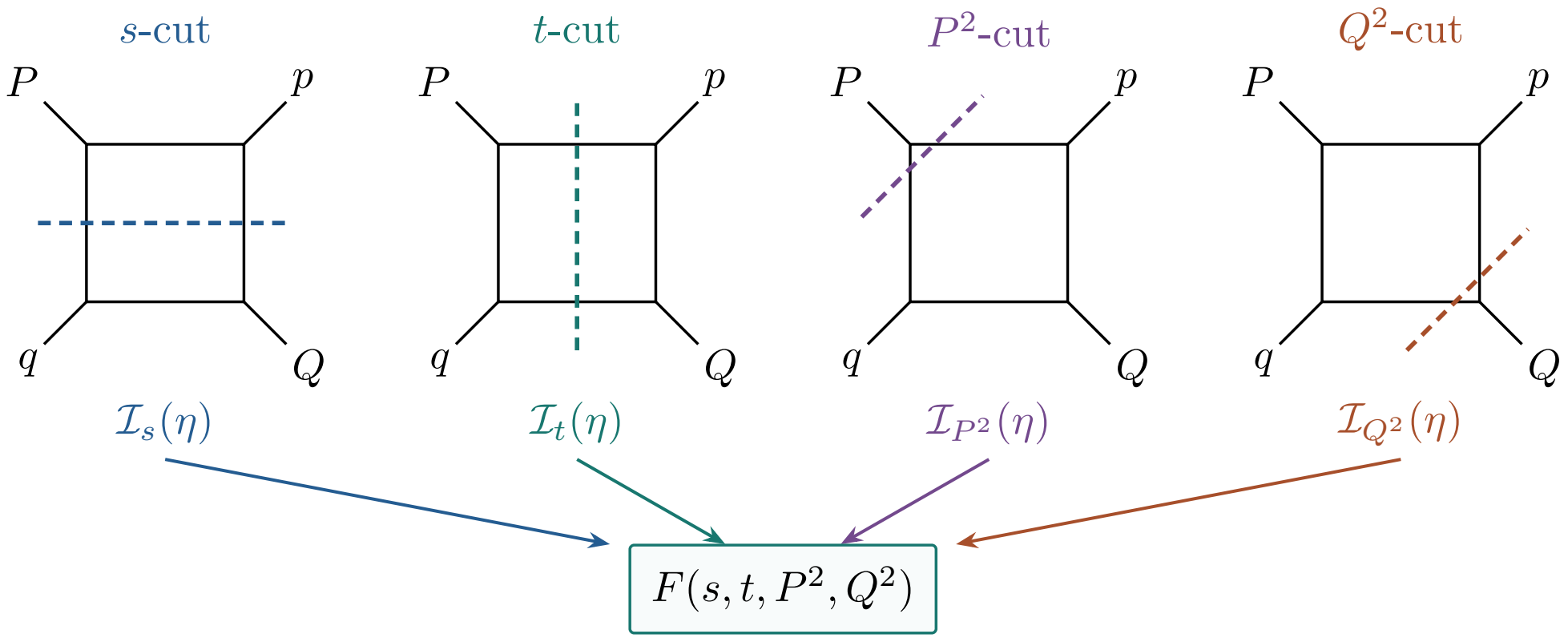

Let $p$ and $q$ be the massless corners and $P$ and $Q$ the massive corners of the box, ordered as in Figure~\ref{fig:fourcuts}. We use the conventions of~\cite{BST},
\begin{equation}\label{eq:kinematics}
\begin{aligned}
 &p^2=q^2=0,\qquad P+p+Q+q=0,\qquad
 s\coloneqq(P+p)^2,\quad t\coloneqq(P+q)^2,\\
 &u\coloneqq(p+q)^2=2p\cdot q=P^2+Q^2-s-t .
\end{aligned}
\end{equation}

\noindent We use $\eps$ for the dimensional regulator and $\varepsilon>0$ for the causal prescription. We work in $D=4-2\eps$ dimensions and suppress the common loop prefactors and the dimensional-regularisation scale factor $(\mu^2)^\eps$, which is restored by replacing $(-x)^{-\eps}$ by $(-x/\mu^2)^{-\eps}$. Throughout, $F$ denotes the two-mass easy box function, that is the dimensionally regulated scalar box integral with massless internal lines and the external invariants above, as defined in~\cite{Bern:1993kr}. Its overall normalisation and its Feynman-parameter representation are given in Appendix~\ref{app:details}.

\begin{figure}[htbp]
\centering
\begin{tikzpicture}[x=1cm,y=1cm,line width=.7pt,
  vert/.style={circle,draw=cutteal,fill=cutteal!8,minimum size=10mm,inner sep=1pt,font=\footnotesize},
  every node/.style={font=\small}]
 \node[vert] (a) at (-1.8,0) {MHV};
 \node[vert] (b) at (1.8,0) {MHV};
 \draw (a) to[bend left=42] (b);
 \draw (a) to[bend right=42] (b);
 \node at (-1.05,1.05) {$L_1$};
 \draw[-{Stealth[length=1.9mm]}] (-.75,1.05)--(-.2,1.05);
 \node at (1.05,-1.05) {$L_2$};
 \draw[-{Stealth[length=1.9mm]}] (.75,-1.05)--(.2,-1.05);
 \draw[cutrust,densely dashed,line width=.9pt] (0,-1.35)--(0,1.35);
 \draw (a)--(-3.0,.75) (a)--(-3.15,0) (a)--(-3.0,-.75);
 \draw (b)--(3.0,.75) (b)--(3.15,0) (b)--(3.0,-.75);
 \node[left] at (-3.2,0) {$P_L$};
 \node[right] at (3.2,0) {$-P_L$};
\end{tikzpicture}
\caption{A one-loop MHV diagram: two MHV vertices joined by the propagators $L_1$ and $L_2$, with momenta flowing as indicated. The external legs on the left carry the total momentum $P_L=L_1-L_2$, and those on the right $-P_L$. The dashed line is the two-particle cut of the dispersion integral.}
\label{fig:mhvloop}
\end{figure}
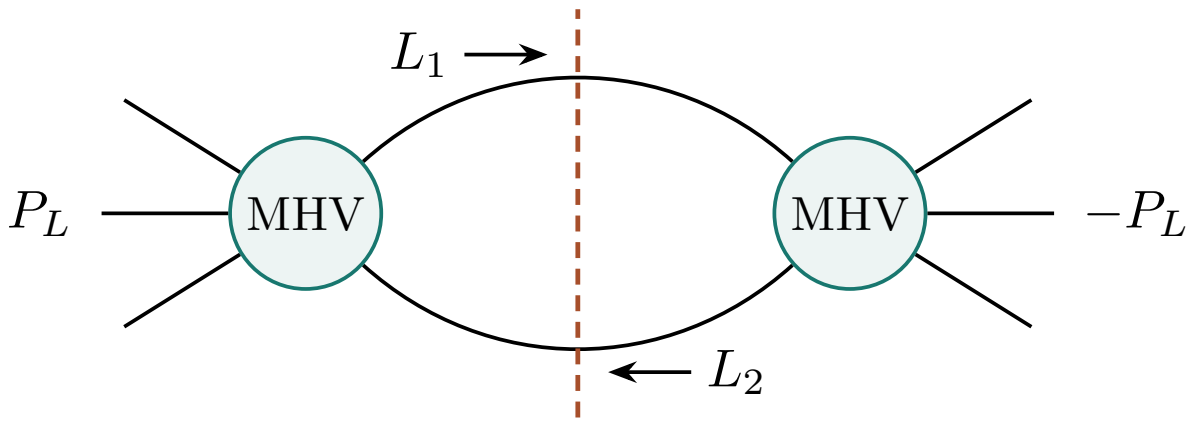

Following~\cite{BST}, we use the null reference vector $\eta=|\eta\rangle[\eta|$, whose anti-holomorphic spinor is the CSW reference spinor, and write the momenta $L_1$ and $L_2$ of the two propagators joining the MHV vertices in Figure~\ref{fig:mhvloop} as
\begin{equation}\label{eq:shift}
 L_i=\ell_i+z_i\eta,\qquad \ell_i^2=\eta^2=0,\qquad z\coloneqq z_1-z_2 .
\end{equation}
Starting with the scalar propagators $1/(L_i^2+i\varepsilon)$, the loop measure separates into a two-particle phase-space measure and the dispersion measure derived in~\cite{BST,BST2},
\begin{equation}\label{eq:BSTdispersionmeasure}
 \frac{\dd P_{L;z}^{\,2}}{P_{L;z}^{\,2}-P_L^2-i\varepsilon},\qquad
 P_{L;z}\coloneqq P_L-z\eta,\qquad P_{L;z}^{\,2}>0,
\end{equation}
where $P_L=L_1-L_2$ is the momentum through the cut in Figure~\ref{fig:mhvloop}, so that $P_{L;z}=\ell_1-\ell_2$ is the total momentum of the two on-shell particles.

\noindent For the $s$, $t$, $P^2$ and $Q^2$ channels we take $P_L=P+p$, $P+q$, $P$ and $-Q$, respectively, where the last choice follows from momentum conservation, $P+p+q=-Q$. In all four channels $P_{L;z}$ is then obtained by the same shift of the two massive corners, with $p$ and $q$ fixed. We therefore define
\begin{equation}\label{eq:shiftedinvariants}
\begin{aligned}
 P_z&\coloneqq P-z\eta,\qquad Q_z\coloneqq Q+z\eta,\\
 s_z&\coloneqq(P_z+p)^2,\qquad t_z\coloneqq(P_z+q)^2,
\end{aligned}
\end{equation}
and note that the four shifted invariants $s_z$, $t_z$, $P_z^2$ and $Q_z^2$ are linear in $z$, since $\eta$ is null. We label the channels by $k$ and write
\begin{equation}\label{eq:slopes}
\begin{aligned}
 x_k(z)&\coloneqq x_k+zw_k,\qquad (x_s,x_t,x_{P^2},x_{Q^2})\coloneqq(s,t,P^2,Q^2),\\
 (w_s,w_t,w_{P^2},w_{Q^2})
 &\coloneqq\bigl(-2\eta\cdot(P+p),-2\eta\cdot(P+q),-2\eta\cdot P,2\eta\cdot Q\bigr),
\end{aligned}
\end{equation}
so that the sign of $w_k$ tells us whether $x_k(z)$ increases or decreases with $z$. We begin in the Euclidean region, $s,t,P^2,Q^2<0$, with a generic real null $\eta$, so that all $w_k$ are nonzero. A direction for which some $w_k$ vanish can be reached by taking a limit after combining the four contributions.

The phase-space integral in channel $k$ has support on the half-line
\begin{equation}\label{eq:ranges}
 C_k\coloneqq\{z\in\mathbb R:x_k(z)>0\},\qquad
 \varsigma_k\coloneqq\operatorname{sgn}(w_k),
\end{equation}
which starts at the threshold $z=-x_k/w_k$ and extends to $\varsigma_k\infty$.%
\footnote{We say that channel $k$ is open at $z$ when $z\in C_k$, that is when its shifted invariant $x_k(z)$ is positive and the corresponding two-particle cut has support. The ranges $C_k$ can overlap, so that several channels can be open at the same value of $z$.
}

The spinor algebra in Appendix~B of~\cite{BST} gives the same numerator $D_z/2$ for all four cuts, where
\begin{equation}\label{eq:numerator}
 D_z\coloneqq P_z^2Q_z^2-s_zt_z,\qquad a_z\coloneqq\frac{u}{D_z} ,
\end{equation}
and the phase-space integrals can be cast in the form 
\begin{equation}\label{eq:cut}
 \Delta_k(z;\eta)=-\frac{2i\sin(\pi\eps)}{\eps^2}\,
 \sigma_k x_k(z)^{-\eps}h\bigl(a_zx_k(z)\bigr),\qquad z\in C_k,
\end{equation}
with
\begin{equation}\label{eq:h}
 h(y)\coloneqq\hF(1,-\eps;1-\eps;y),\qquad
 (\sigma_s,\sigma_t,\sigma_{P^2},\sigma_{Q^2})\coloneqq(1,1,-1,-1).
\end{equation}
For the real kinematics we are considering, $a_z<0$ as shown in Appendix~\ref{app:details}. Thus the argument of $h$ is negative on $C_k$, even when several channels are open.

Besides the relative sign $\sigma_k$ of each cut in~\eqref{eq:cut}, a second sign $\varsigma_k$, defined in~\eqref{eq:ranges}, enters when we change the integration variable from the invariant mass $x'=P_{L;z}^{\,2}$ to $z$. Setting $P_L^2=x_k$ and $x'=x_k+zw_k$ in~\eqref{eq:BSTdispersionmeasure}, we find
\begin{equation}\label{eq:invariantdispersion}
 \begin{aligned}
 \mathcal I_k(\eta)
 &\coloneqq\frac{1}{2\pi i}\int_0^\infty
   \frac{\dd x'}{x'-x_k-i\varepsilon}\,
   \Delta_k\!\left(\frac{x'-x_k}{w_k};\eta\right)\\
 &=\frac{1}{2\pi i}\int_{C_k}
   \frac{\dd z}{\varsigma_k z-i\varepsilon}\,\Delta_k(z;\eta).
 \end{aligned}
\end{equation}
In the second line we integrate with $z$ increasing on $C_k$, reversing the limits when $w_k<0$. The Jacobian is then $|w_k|$, and we have absorbed a positive factor $1/|w_k|$ into $\varepsilon$. We note that all four invariants in $\Delta_k$ are evaluated at the same $z=(x'-x_k)/w_k$, so that the other three vary as we integrate over $x'$.

In the Euclidean region, where $x_k<0$, the condition $x_k+zw_k>0$ implies $\varsigma_kz=|z|$ and excludes $z=0$, so that the prescription can be dropped and the four contributions take the compact form
\begin{equation}\label{eq:MHV}
 \M_\eta\coloneqq\sum_k\mathcal I_k(\eta),\qquad
 \mathcal I_k(\eta)=\frac{1}{2\pi i}\int_{C_k}
       \frac{\dd z}{|z|}\,\Delta_k(z;\eta).
\end{equation}
For $x_k>0$, on the other hand, the range $C_k$ contains $z=0$, which corresponds to the original dispersion pole $x'=x_k$, and we must keep the $i\varepsilon$ prescription in~\eqref{eq:invariantdispersion}. The continuation to physical kinematics, $x_k\to x_k+i\varepsilon$, is made on the combined expression, as in (5.48) of~\cite{BST2}. For generic $\eta$, the integrals~\eqref{eq:MHV} converge for $0<\operatorname{Re}\eps<1$ after continuation of the phase-space result, and below we continue their sum to small negative $\eps$.

We will now see how the four integrands in~\eqref{eq:MHV} arise from a single discontinuity.

\subsection{The discontinuity in \texorpdfstring{$z$}{z}}\label{sec:reconstruct}

Applying the shift~\eqref{eq:shiftedinvariants} to the box function, with $z$ complex, we define
\begin{equation}\label{eq:shiftedbox}
 F(z)\coloneqq F(s_z,t_z,P_z^2,Q_z^2).
\end{equation}
To compute the discontinuity of $F(z)$ we write the box as an integral over two Feynman parameters $\alpha$ and $\beta$. As shown in Appendix~\ref{app:details}, we have
\begin{equation}\label{eq:boxparams}
 F(z)=-\frac{1+\eps}{\eps}\,D_z
       \int_0^1\dd\alpha\int_0^1\dd\beta\,
       [-V_z(\alpha,\beta)]^{-2-\eps},
\end{equation}
where
\begin{equation}\label{eq:V}
\begin{aligned}
 V_z(\alpha,\beta)&\coloneqq(P_z+\alpha p+\beta q)^2\\
 &=P_z^2+\alpha(s_z-P_z^2)+\beta(t_z-P_z^2)+u\alpha\beta .
\end{aligned}
\end{equation}
At the four corners of the unit square $0\le\alpha,\beta\le1$ we have
\begin{equation}\label{eq:corners}
\begin{aligned}
 V_z(0,0)&=P_z^2,& V_z(1,0)&=s_z,\\
 V_z(0,1)&=t_z,& V_z(1,1)&=Q_z^2,
\end{aligned}
\end{equation}
so that each corner corresponds to one of the four channels in~\eqref{eq:cut}. If we can write the discontinuity as the integral of a mixed derivative in $\alpha$ and $\beta$, the two integrations will give us one term for each channel.

Since $\eta$ is null, $V_z$ is linear in $z$,
\begin{equation}\label{eq:linearparameter}
 \begin{aligned}
 V_z&=V_0+zW,\qquad W\coloneqq-2\eta\cdot(P+\alpha p+\beta q),\\
 V_0&=(1-\alpha)(1-\beta)P^2+\alpha(1-\beta)s
          +(1-\alpha)\beta\,t+\alpha\beta\,Q^2 .
 \end{aligned}
\end{equation}
In the Euclidean region~\eqref{eq:linearparameter} gives $-V_0\ge\min\{-s,-t,-P^2,-Q^2\}>0$ throughout the square.

We would like to take the discontinuity of~\eqref{eq:boxparams} under the integral sign. For $-1<\operatorname{Re}\eps<0$ the singularity at $V_z=0$ becomes integrable if we can reduce the power of $-V_z$ in the denominator from $2+\eps$ to $1+\eps$. To this end we use the identities
\begin{equation}\label{eq:parameterderivatives}
 (\partial_\alpha V_z)(\partial_\beta V_z)
 =uV_z-D_z=-D_z(1-a_zV_z),\qquad
 \partial_\alpha\partial_\beta V_z=u,
\end{equation}
which follow from~\eqref{eq:V}. Differentiating $(-V_z)^{-\eps}$ once with respect to each parameter we obtain
\begin{equation}\label{eq:IRderivative}
 \partial_\alpha\partial_\beta(-V_z)^{-\eps}
 =-\eps(1+\eps)D_z(-V_z)^{-2-\eps}
  -\eps^2u(-V_z)^{-1-\eps}.
\end{equation}
The first term on the right-hand side is $\eps^2$ times the integrand of~\eqref{eq:boxparams}. Integrating over the square and denoting the contribution of the four corners by $F_{\rm IR}(z)$, we find
\begin{subequations}\label{eq:IRboxsubtraction}
\begin{equation}\label{eq:boxsplit}
 F(z)=F_{\rm IR}(z)+u\int_0^1\dd\alpha\int_0^1\dd\beta\,(-V_z)^{-1-\eps},
\end{equation}
with
\begin{equation}\label{eq:IRpart}
 F_{\rm IR}(z)\coloneqq-\frac{1}{\eps^2}\sum_k\sigma_k[-x_k(z)]^{-\eps}.
\end{equation}
\end{subequations}
For negative channel invariants the integral in~\eqref{eq:boxsplit} is finite as $\eps\to0$, so that all the infrared poles of the box are contained in~\eqref{eq:IRpart}. The subtraction has also replaced the prefactor $D_z$ of~\eqref{eq:boxparams} by $u$, so that the integral in~\eqref{eq:boxsplit} depends on $z$ only through $V_z$.

We take the logarithms of $-V_z$ and $-x_k(z)$ in~\eqref{eq:IRboxsubtraction} to be real at $z=0$, where their arguments are positive. For real $z$ we define the discontinuity of $F$ by
\begin{equation}\label{eq:discdefinition}
 \Disc_z F(z)\coloneqq\lim_{\varepsilon\to0^+}\big[F(z+i\varepsilon)-F(z-i\varepsilon)\big].
\end{equation}
Let us first compute the discontinuity of $F_{\rm IR}$. Since $x_k(z\pm i\varepsilon)=x_k(z)\pm i\varepsilon w_k$, the two sides of the cut are interchanged when $w_k<0$. Thus, from~\eqref{eq:IRpart},
\begin{equation}\label{eq:IRjump}
 \Disc_z F_{\rm IR}(z)
 =-\frac{2i\sin(\pi\eps)}{\eps^2}
   \sum_{k:\,z\in C_k}\varsigma_k\sigma_k\,x_k(z)^{-\eps}.
\end{equation}
This is just the sum of the cuts~\eqref{eq:cut}, each multiplied by $\varsigma_k$, with $h$ replaced by 1, so that $F_{\rm IR}$ accounts for the constant term of $h$ in each cut. Using $\varsigma_k=\operatorname{sgn}(z)$ on $C_k$, the rest of the cuts is
\begin{subequations}
\begin{equation}\label{eq:cutdifference}
 \sum_{k:\,z\in C_k}\varsigma_k\Delta_k(z;\eta)-\Disc_z F_{\rm IR}(z)
 =-\frac{2i\sin(\pi\eps)}{\eps^2}\operatorname{sgn}(z)
    \sum_k\sigma_k J_z(x_k(z)),
\end{equation}
where
\begin{equation}\label{eq:J}
 J_z(X)\coloneqq\theta(X)\,X^{-\eps}\big[h(a_zX)-1\big].
\end{equation}
\end{subequations}
Up to the common prefactor, $\sigma_kJ_z(x_k(z))$ is the cut in channel $k$ without the constant term of $h$, and it vanishes when the channel is closed. So far we have only rewritten the cuts, and~\eqref{eq:cutdifference} is what the discontinuity of the integral in~\eqref{eq:boxsplit} must be if the four cuts are to be the discontinuity of the box. We will now show that this is the case.

By~\eqref{eq:linearparameter} we have $-V_{z\pm i\varepsilon}=-V_z\mp i\varepsilon W$, so that the two values of $(-V_z)^{-1-\eps}$ differ only for $V_z>0$, where
\begin{subequations}
\begin{equation}\label{eq:discsign}
 zW=V_z-V_0>0,\qquad \operatorname{sgn}(W)=\operatorname{sgn}(z),
\end{equation}
and hence
\begin{equation}\label{eq:parameterboundaryvalues}
 \lim_{\varepsilon\to0^+}[-V_{z\pm i\varepsilon}]^{-1-\eps}
 =-V_z^{-1-\eps}e^{\pm i\pi\eps\operatorname{sgn}(z)}\qquad(V_z>0).
\end{equation}
For $-1<\operatorname{Re}\eps<0$ we can take the discontinuity under the integral sign in~\eqref{eq:boxsplit}, obtaining
\begin{equation}\label{eq:bulkdisc}
 \Disc_z[F(z)-F_{\rm IR}(z)]
 =-2i\sin(\pi\eps)\operatorname{sgn}(z)\,u
 \int_0^1\dd\alpha\int_0^1\dd\beta\,\theta(V_z)V_z^{-1-\eps}.
\end{equation}
\end{subequations}
By~\eqref{eq:corners}, $J_z(V_z)$ takes the four values $J_z(x_k(z))$ at the corners of the square. To obtain the sum in~\eqref{eq:cutdifference} we will therefore try to write the integrand in~\eqref{eq:bulkdisc} as a mixed derivative of $J_z(V_z)$.

In differentiating $X^{-\eps}h(a_zX)$ at fixed $z$ we encounter the combination $yh'(y)-\eps h(y)$, where $y=a_zX$. From the series for the hypergeometric function in~\eqref{eq:h},
\begin{equation}\label{eq:hypergeometricseries}
 h(y)=1-\eps\sum_{n=1}^{\infty}\frac{y^n}{n-\eps},
 \qquad |y|<1,
\end{equation}
we see that the operator $y\,\dd/\dd y-\eps$ cancels $n-\eps$ in each term, leaving a geometric series and hence the remarkably simple relation
\begin{equation}\label{eq:hypergeometriccancellation}
 yh'(y)-\eps h(y)=-\frac{\eps}{1-y}.
\end{equation}
The hypergeometric function has disappeared. Moreover, setting $y=a_zV_z$, we recognise in the denominator the very same factor $1-a_zV_z$ which appears in~\eqref{eq:parameterderivatives}.

Since $a_z<0$, we need only continue~\eqref{eq:hypergeometriccancellation} along the negative real axis. Applying it to~\eqref{eq:J} we find, for $X>0$,
\begin{equation}\label{eq:Jderivative}
 \begin{aligned}
 J_z'(X)&=X^{-1-\eps}\big[yh'(y)-\eps h(y)+\eps\big]_{y=a_zX}
        =-\frac{\eps a_z X^{-\eps}}{1-a_zX},\\
 (uX-D_z)J_z'(X)&=-D_z(1-a_zX)J_z'(X)=\eps u X^{-\eps}.
 \end{aligned}
\end{equation}
Setting $X=V_z$ in~\eqref{eq:Jderivative} and using~\eqref{eq:parameterderivatives}, we now obtain the desired total derivative,
\begin{equation}\label{eq:totalderivative}
 \begin{aligned}
 \partial_\alpha\partial_\beta J_z(V_z)
 &=(uV_z-D_z)J_z''(V_z)+uJ_z'(V_z)\\
 &=\frac{\dd}{\dd V_z}\big[(uV_z-D_z)J_z'(V_z)\big]\\
 &=-\eps^2u\,\theta(V_z)V_z^{-1-\eps}.
 \end{aligned}
\end{equation}
Since $h(a_zX)-1=O(X)$ near the origin, both $J_z$ and $J_z'$ vanish there for $\operatorname{Re}\eps<0$. Thus there is no extra term at $V_z=0$, and integrating over the square we find
\begin{equation}\label{eq:boundaryterms}
 \begin{aligned}
 \eps^2u\int_0^1\!\dd\alpha\int_0^1\!\dd\beta\,
             \theta(V_z)V_z^{-1-\eps}
 &=J_z(s_z)+J_z(t_z)-J_z(P_z^2)-J_z(Q_z^2)\\
 &=\sum_k\sigma_k J_z(x_k(z)).
 \end{aligned}
\end{equation}
Substituting~\eqref{eq:boundaryterms} in~\eqref{eq:bulkdisc} we recover~\eqref{eq:cutdifference}, as anticipated. Adding back the discontinuity of $F_{\rm IR}$ we obtain
\begin{equation}\label{eq:jump}
\begin{aligned}
 \Disc_zF(z)
 &=-\frac{2i\sin(\pi\eps)}{\eps^2}\,\operatorname{sgn}(z)
   \sum_{k:\,z\in C_k}\sigma_k x_k(z)^{-\eps}h(a_zx_k(z))\\
 &=\sum_{k:\,z\in C_k}\varsigma_k\Delta_k(z;\eta).
\end{aligned}
\end{equation}
Thus each cut contributes to the discontinuity on its own range $C_k$, even when several channels are open. On $C_k$ we have $\varsigma_k/z=1/|z|$, which gives just the measure in~\eqref{eq:MHV}. Both sides of~\eqref{eq:jump} still depend on $\eta$, through the shifted invariants and through $a_z$, and this dependence disappears only after the integration over $z$.

\subsection{The dispersion relation}\label{sec:dispersion}

It remains to show that the dispersion integral of~\eqref{eq:jump} gives $F(0)$. We keep the infrared part separate, since its integral and that of the remainder are most easily evaluated in different ranges of $\eps$. For the constant term in $h$ we use~\eqref{eq:invariantdispersion} and rescale $x'$ by $-x_k$, obtaining for $0<\operatorname{Re}\eps<1$
\begin{equation}\label{eq:infrared}
 \begin{aligned}
 -\frac{\sigma_k\sin(\pi\eps)}{\pi\eps^2}
 \int_0^\infty\frac{\dd x'\,(x')^{-\eps}}{x'-x_k}
 &=-\frac{\sigma_k}{\eps^2}\frac{\sin(\pi\eps)}{\pi}
       \Gamma(\eps)\Gamma(1-\eps)(-x_k)^{-\eps}\\
 &=-\frac{\sigma_k}{\eps^2}(-x_k)^{-\eps}.
 \end{aligned}
\end{equation}
This is independent of $\eta$ in each channel. Summing over $k$ and continuing in $\eps$ we recover $F_{\rm IR}(0)$ in~\eqref{eq:IRpart}, so that
\begin{equation}\label{eq:MHVsplit}
 \begin{aligned}
 \M_\eta&=F_{\rm IR}(0)+\M_\eta^{\rm rem},\\
 \M_\eta^{\rm rem}
 &\coloneqq\frac{\sin(\pi\eps)}{\pi\eps^2}\sum_k\sigma_k
   \int_{C_k}\frac{\dd z}{|z|}\,x_k(z)^{-\eps}
                   [1-h(a_zx_k(z))].
 \end{aligned}
\end{equation}
For generic $\eta$ we have $a_zx_k(z)=O(1/z)$ at infinity, so that the subtraction gives convergence for $\operatorname{Re}\eps>-1$. At threshold $1-h(a_zx_k(z))=O(x_k(z))$, giving convergence for $\operatorname{Re}\eps<2$. We can thus work in the range $-1<\operatorname{Re}\eps<0$ of~\eqref{eq:bulkdisc}.

To recover the integral in~\eqref{eq:boxsplit} at $z=0$, we use~\eqref{eq:cutdifference} and~\eqref{eq:bulkdisc} to combine the four contributions into a single dispersion integral,
\begin{equation}\label{eq:remainderdispersion}
 \begin{aligned}
 \M_\eta^{\rm rem}
 &=\frac{1}{2\pi i}\int_{-\infty}^{\infty}
         \frac{\dd z}{z}\,\Disc_z[F(z)-F_{\rm IR}(z)]\\
 &=-\frac{u\sin(\pi\eps)}{\pi}\int_0^1\dd\alpha\int_0^1\dd\beta
       \int_{V_z>0}\frac{\dd z}{|z|}\,V_z^{-1-\eps}.
 \end{aligned}
\end{equation}
At fixed $\alpha$ and $\beta$ the only dependence on $\eta$ is through $W$. For $W\ne0$ we set $X=V_0+zW$ and reverse the limits if $W<0$, so that
\begin{equation}\label{eq:directcheckintegral}
 \begin{aligned}
 \int_{V_z>0}\frac{\dd z}{|z|}\,V_z^{-1-\eps}
 &=\int_0^\infty\frac{\dd X}{|W|}\,\frac{|W|}{X-V_0}\,X^{-1-\eps}\\
 &=(-V_0)^{-1-\eps}B(-\eps,1+\eps)
 =-\frac{\pi}{\sin(\pi\eps)}(-V_0)^{-1-\eps}.
 \end{aligned}
\end{equation}
This is just the dispersion relation in $z$ for $(-V_z)^{-1-\eps}$, which at fixed $\alpha$ and $\beta$ has a single cut and vanishes at infinity for $\operatorname{Re}\eps>-1$, and the dependence on $W$ has cancelled. Since $-V_0$ is bounded away from zero by~\eqref{eq:linearparameter}, the order of the integrations in~\eqref{eq:remainderdispersion} can be exchanged.

Substituting~\eqref{eq:directcheckintegral} in~\eqref{eq:remainderdispersion} we find
\begin{equation}\label{eq:dispersion}
 \M_\eta^{\rm rem}
 =u\int_0^1\dd\alpha\int_0^1\dd\beta\,(-V_0)^{-1-\eps}
 =F(0)-F_{\rm IR}(0),
\end{equation}
where the last equality follows from~\eqref{eq:boxsplit}. Adding back the infrared part as in~\eqref{eq:MHVsplit} we obtain
\begin{equation}\label{eq:main}
 \M_\eta=F(s,t,P^2,Q^2),
\end{equation}
as anticipated in~\eqref{eq:overview}. The dependence on $\eta$ has thus cancelled in the four contributions to a single box, before expanding in $\eps$, and we did not need to assume anything about the behaviour of the box itself at large $z$.

\paragraph{The finite remainder.}
To obtain the finite remainder it suffices to expand $h$ in~\eqref{eq:MHVsplit} to first order in $\eps$,
\begin{equation}\label{eq:hfinitelimit}
 h(y)=1+\eps\log(1-y)+O(\eps^2),\qquad
 \frac{\sin(\pi\eps)}{\pi\eps^2}[1-h(y)]\longrightarrow-\log(1-y).
\end{equation}
For generic $\eta$ we can take this limit in each of the four integrals separately, and we find
\begin{subequations}
\begin{equation}\label{eq:finiteboxdispersion}
 \begin{aligned}
 F^{\rm fin}(s,t,P^2,Q^2)&\coloneqq\lim_{\eps\to0}[F(0)-F_{\rm IR}(0)]\\
 &=-\sum_k\sigma_k\int_{C_k}\frac{\dd z}{|z|}
                         \log[1-a_zx_k(z)].
 \end{aligned}
\end{equation}
By~\eqref{eq:main} the sum is independent of $\eta$, and it reproduces the four dilogarithms of~\cite{BST,DN},
\begin{equation}\label{eq:dilogarithms}
 F^{\rm fin}(s,t,P^2,Q^2)
 =\operatorname{Li}_2(1-aP^2)+\operatorname{Li}_2(1-aQ^2)
  -\operatorname{Li}_2(1-as)-\operatorname{Li}_2(1-at),
\end{equation}
where $a\coloneqq u/D_0$. The dilogarithms can also be obtained directly from~\eqref{eq:dispersion} at $\eps=0$, by the argument which led to~\eqref{eq:totalderivative}. Since $(uX-D_0)\,\dd\operatorname{Li}_2(1-aX)/\dd X=-u\log(aX)$, the identities~\eqref{eq:parameterderivatives} at $z=0$ give
\begin{equation}\label{eq:dilogcheck}
 \begin{aligned}
 F^{\rm fin}(s,t,P^2,Q^2)&=u\int_0^1\dd\alpha\int_0^1\dd\beta\,\frac{1}{-V_0},\\
 \partial_\alpha\partial_\beta\operatorname{Li}_2(1-aV_0)
 &=\frac{\dd}{\dd V_0}\big[-u\log(aV_0)\big]=\frac{u}{-V_0},
 \end{aligned}
\end{equation}
\end{subequations}
so that the integral over the square is the sum of the dilogarithm at the four corners~\eqref{eq:corners}, with the signs of~\eqref{eq:dilogarithms}. For physical kinematics we continue the sum with $x_k\to x_k+i\varepsilon$, as in Section~\ref{sec:cuts}. For $\eta=p$ or $\eta=q$ we must combine the channels in pairs before taking the limit in~\eqref{eq:finiteboxdispersion}, as we now explain.

\subsection{Special choices of the reference spinor}\label{sec:remarks}

Let us finally return to the choices $\eta=p$ or $\eta=q$ made in~\cite{BST}. In either case $D_z$ and $a_z$ are constant, as in (5.4) of~\cite{BST}, so that $a_z=a$ and the four integrals in~\eqref{eq:invariantdispersion} contain the same function of $x'$, with
\begin{equation}\label{eq:tail}
 (x')^{-\eps}h(ax')\longrightarrow
 \Gamma(1+\eps)\Gamma(1-\eps)(-a)^\eps\qquad(x'\to\infty),
\end{equation}
for $a<0$ and $-1<\operatorname{Re}\eps<1$. Each integral diverges logarithmically at infinity, but we can cancel the divergence by combining channels with opposite $\sigma_k$ before integrating. For example, the $s$ and $P^2$ channels give
\begin{equation}\label{eq:pairedkernel}
 \frac1{x'-s}-\frac1{x'-P^2}
   =\frac{s-P^2}{(x'-s)(x'-P^2)}=O((x')^{-2}).
\end{equation}
For $\eta=p$ the channels with equal slopes are $(s,P^2)$ and $(t,Q^2)$, and for $\eta=q$ they are $(s,Q^2)$ and $(t,P^2)$. Each pair converges separately, as in~\cite{BST}, and either pairing gives
\begin{equation}\label{eq:specialcombined}
\begin{aligned}
 \M_{\eta=p\,\text{or}\,q}={}&-\frac{\sin(\pi\eps)}{\pi\eps^2}
 \int_0^\infty\dd x'\,(x')^{-\eps}h(ax')\\
 &\times\left[\frac{s-P^2}{(x'-s)(x'-P^2)}
             +\frac{t-Q^2}{(x'-t)(x'-Q^2)}\right].
\end{aligned}
\end{equation}
The sum of the two kernels behaves as $-u/(x')^2+O((x')^{-3})$ at infinity. While two channels of opposite sign suffice for convergence, all four are needed to reconstruct the box with its infrared poles in $\eps$.

This is the integral evaluated in~\cite{BST}, and it also follows from the argument of Section~\ref{sec:dispersion}: since the slopes in each pair are equal, the two channels can be combined at the same $x'$ or at the same $z$ with the same result.

One-mass and massless boxes follow by combining the four contributions, continuing to $\operatorname{Re}\eps<0$, and then taking the massless limits. For generic $\eta$, taking $P^2\to0$ does not by itself remove the $P^2$-channel integral, whose remainder need not vanish separately.

Finally, the finite-$\eps$ identity~\eqref{eq:main} concerns the four contributions to one scalar box, with the phase-space measure continued to $D$ dimensions as in~\cite{BST,BST2}.

\section*{Acknowledgements}

We thank Bill Spence for a very enjoyable two-decade collaboration on amplitudes and in particular loop MHV diagrams. We used Claude (Anthropic) and ChatGPT (OpenAI) in developing and checking the calculations and in preparing this manuscript. The authors take responsibility for the final content.
This work was
supported by the Science and Technology Facilities Council (STFC) Consolidated
Grants ST/X00063X/1 (UKRI11726) \textit{``Amplitudes, Strings \& Duality''} and UKRI4238 \textit{``Amplitudes, Strings \& Duality''}.
No new data were generated or analysed during this study.

\newpage
\addtocontents{toc}{\protect\setcounter{tocdepth}{1}}
\appendix

\section{Forward completion of the MHV expansion}\label{app:truncatedstates}

In this appendix we prove~\eqref{eq:lessforwardidentity}: the first reference variation of the opened sum $\mathcal S_i$ vanishes at fixed cut momentum. The opened sum differs from the complete tree-level MHV expansion by the missing diagrams of Figure~\ref{fig:forwardcases}, which for $\mathcal N=1,2$ are singular in the forward limit. These singular terms are discussed in~\cite{CH,Benincasa}, and we saw in Section~\ref{sec:openedproof} that their sum need not have a forward limit. Here we need only its first reference variation, and we group the diagrams rather than assign a separate forward limit to each singular attachment. The distinction matters before integration, and also when sewing one-loop expressions into higher-loop diagrams, where a term which integrated to zero in isolation need not remain scaleless.

In Section~\ref{app:regulatedtree} we separate the two forward momenta by an on-shell deformation and reduce~\eqref{eq:lessforwardidentity} to a statement about the missing diagrams, and in Section~\ref{app:statesums} we sum over the states of the forward pair. In Section~\ref{app:mhvforward} we treat MHV loops, for which only the regular, soft and external attachments of Figure~\ref{fig:forwardcases} arise. In Section~\ref{app:beyondmhv} we extend the argument to a general amplitude, where the internal attachments also appear. Other external states and our numerical checks are discussed in Section~\ref{app:otherstates}.

\subsection{The regulated tree}\label{app:regulatedtree}

We regulate the forward limit by separating the angle spinors of the two forward legs, keeping all momenta on shell. Write $\widehat L_i=|\lambda\rangle[\tilde\lambda|$, label the forward legs $a\coloneqq\widehat L_i$ and $b\coloneqq-\widehat L_i'$, and take
\begin{equation}\label{eq:forwardregulator}
 \widehat L_i'\coloneqq(|\lambda\rangle+\kappa|\alpha\rangle)[\tilde\lambda|,
 \qquad |\alpha\rangle\coloneqq|1\rangle+|n\rangle .
\end{equation}
The mismatch $\widehat L_i'-\widehat L_i=\kappa|\alpha\rangle[\tilde\lambda|$ is then absorbed by the same shift of the square spinors of the two external legs adjacent to the cut, $p_1$ and $p_n$ in Figure~\ref{fig:opening},
\begin{equation}\label{eq:mismatch}
 [1|\to[1|+\kappa[\tilde\lambda|,\qquad
 [n|\to[n|+\kappa[\tilde\lambda| ,
\end{equation}
which is the reason for the choice of $|\alpha\rangle$ in~\eqref{eq:forwardregulator}. We choose the external spinors so that $\langle\lambda\alpha\rangle\ne0$ and use the conventions $2p\cdot q=\langle pq\rangle[qp]$, $|{-p}\rangle=-|p\rangle$ and $|{-p}]=|p]$. All momenta are held fixed while the reference spinor varies, and the reference variation is taken before sending $\kappa$ to zero.

At fixed $\kappa$ the two forward legs still have $(a+b)^2=0$, and to define the tree we also displace $[b|$ slightly, as described for the soft attachment in Section~\ref{app:mhvforward}, removing this displacement before $\kappa$. For nonzero $\kappa$ the tree amplitude $\mathcal T_i^{(\kappa)}$ with the two additional legs $a$ and $b$, summed over their states and with the external momenta shifted as in~\eqref{eq:mismatch}, is reference independent. We split its MHV expansion into the opened sum $\mathcal S_i^{(\kappa)}$ and the sum $\mathcal M_i^{(\kappa)}$ of the missing diagrams,
\begin{equation}\label{eq:forwardcompletion}
 \mathcal T_i^{(\kappa)}
 =\mathcal S_i^{(\kappa)}+\mathcal M_i^{(\kappa)},
 \qquad \delta_\eta\mathcal T_i^{(\kappa)}=0 .
\end{equation}
The opened diagrams have no vanishing denominator near $(\kappa,t)=(0,0)$ at generic kinematics, so the derivative of $\mathcal S_i^{(\kappa)}$ with respect to $t$ has a smooth limit as $\kappa\to0$, which is the derivative of the undeformed opened sum. Hence
\begin{equation}\label{eq:missingvariationtarget}
 \left.\partial_t\mathcal S_i(\widehat L_i;\eta(t))\right|_{t=0}
 =-\lim_{\kappa\to0}\left.\partial_t\mathcal M_i^{(\kappa)}(\eta(t))\right|_{t=0},
\end{equation}
and it remains to show that the right-hand side vanishes.

\subsection{The sum over the forward states}\label{app:statesums}

Omitting a factor of $ig^{n-2}$ and the delta function of momentum conservation for an $n$-point vertex, as in~\eqref{eq:CSWsum}, the MHV supervertices are~\cite{Nair,EHP}
\begin{equation}\label{eq:truncatedvertex}
 V_{\mathcal N=4}=\frac{\delta^{(8)}(\sum_j|j\rangle\chi_j)}{\prod_j\langle j\,j+1\rangle},
 \qquad
 V_{\mathcal N}(r,s)=(-1)^{\mathcal N(\mathcal N-1)/2}
 \frac{\langle rs\rangle^{4-\mathcal N}\delta^{(2\mathcal N)}(\sum_j|j\rangle\chi_j)}
 {\prod_j\langle j\,j+1\rangle}.
\end{equation}
In the second expression $\mathcal N=1,2$, $r$ and $s$ are the two $\Psi$ legs, and all other legs belong to $\Phi$. We denote the Grassmann variables on leg $j$ by $\chi_j^A$, with $A=1,\ldots,\mathcal N$, and use the same variables at both ends of a sewn line. In the attachments of Figure~\ref{fig:forwardcases} the forward legs $a=\widehat L_i$ and $b=-\widehat L_i'$ of Section~\ref{app:regulatedtree} sit on the same vertex, and the sum over the states of the forward pair is the integration over their common Grassmann variable.%
\footnote{We have omitted the opened versions of self-energies on the external legs $p_1$ and $p_n$, which are not part of the amplitude. In the first, the forward legs sit on two three-point vertices with outgoing momenta $(b,p_1,-k)$ and $(a,k,P)$. Since $k|\eta]=|b\rangle[b\eta]+|1\rangle[1\eta]$ and $P|\eta]=-|a\rangle[a\eta]-k|\eta]$, the two Grassmann delta functions for any one supersymmetry index contain the factors $(\chi-[b\eta]\chi_k)(\chi-[a\eta]\chi_P)(\chi_k-\chi_P)$, where $\chi$ is the variable common to the forward legs. Since $[a|=[b|$ in~\eqref{eq:forwardregulator}, the second factor is a combination of the other two and the product vanishes at nonzero $\kappa$, and the same holds for the diagrams on $p_n$.} Since $|a\rangle=|\lambda\rangle$ and $|b\rangle=-(|\lambda\rangle+\kappa|\alpha\rangle)$, the two legs enter the delta function of the vertex through
\begin{equation}\label{eq:Deltadef}
 |\Delta\rangle\coloneqq|a\rangle+|b\rangle=-\kappa|\alpha\rangle,
\end{equation}
and the integration gives, for each index,
\begin{equation}\label{eq:oneindexforward}
 \int\dd\chi^A\,\delta^{(2)}(Q^A_{\rm rest}+|\Delta\rangle\chi^A)
 =\langle Q^A_{\rm rest}\,\Delta\rangle,
 \qquad Q^A_{\rm rest}\coloneqq\sum_{j\ne a,b}|j\rangle\chi_j^A,
\end{equation}
up to a common integration sign. Since $|\Delta\rangle=O(\kappa)$, this supplies one power of $\kappa$ for each retained index. For $\mathcal N=1,2$ there is also the prefactor $\langle rs\rangle^{4-\mathcal N}$ of~\eqref{eq:truncatedvertex}: one of the two $\Psi$ legs is a forward leg, which can be $a$ or $b$, and the other is a remaining leg $r$ of the vertex. Setting $X\coloneqq\langle ra\rangle$ and $Y\coloneqq\langle rb\rangle$ and summing the two assignments, the Grassmann weight of the vertex is
\begin{equation}\label{eq:forwardgrassmannweights}
 \begin{aligned}
 \mathcal W_1&=(X^3+Y^3)\langle Q^1_{\rm rest}\Delta\rangle,\\
 \mathcal W_2&=(X^2+Y^2)\prod_{A=1}^2\langle Q^A_{\rm rest}\Delta\rangle,\\
 \mathcal W_4&=\prod_{A=1}^4\langle Q^A_{\rm rest}\Delta\rangle.
 \end{aligned}
\end{equation}
Since $Y=-X+O(\kappa)$ and $|\Delta\rangle=O(\kappa)$, these numerators have at least two zeros in $\kappa$, four for $\mathcal N=4$. Extracting a negative-helicity gluon at $r$ replaces each Grassmann factor by $X+Y$. Denoting the resulting gluon weights by $W_{\mathcal N}$, we find for the chiral multiplet
\begin{equation}\label{eq:chiralweight}
 W_\chi=W_2-W_1=XY(X+Y)^2,\qquad
 W_{\mathcal N}=W_4-(4-\mathcal N)W_\chi\quad(\mathcal N=1,2),
\end{equation}
and we use this decomposition below for gluon components. Since $W_4=(X+Y)^4$ has two more powers of $\kappa$ than $W_\chi$, the attachments which are singular for the chiral multiplet vanish in $\mathcal N=4$, and from now on we consider the chiral weight $W_\chi$.

\subsection{MHV loops}\label{app:mhvforward}

We begin with a one-loop MHV amplitude. Its diagrams have two MHV vertices, so that an opened diagram is a tree with two vertices, and in a missing diagram the forward legs sit on one of them, which is joined to the other by a single propagator of momentum $P$. There are three cases, depending on how many external legs sit on the vertex of the forward pair, and we label them as in Figure~\ref{fig:forwardcases}.

\paragraph{(a) Regular attachment.}
The vertex of the forward pair has at least two external legs. Then $P$ stays off shell and no bracket other than $\langle ab\rangle$ vanishes as $\kappa\to0$. Since the numerator is $O(\kappa^2)$ and the only singular factor is $1/\langle ab\rangle=O(\kappa^{-1})$, both the attachment and its variation vanish.

\paragraph{(b) Soft attachment.}
The vertex of the forward pair has no external leg, so that it is a three-point vertex joined to the other vertex by the propagator $1/P^2$, with $P=-a-b=\kappa|\alpha\rangle[\tilde\lambda|$. This momentum is null, so that the propagator is singular even at nonzero $\kappa$. To define this diagram we give $[b|$ a small displacement $[\beta|$ in a fixed direction, at fixed $\kappa$,
\begin{equation}\label{eq:regulatornondegenerate}
 [b|=[\tilde\lambda|+[\beta|,\qquad
 P^2=\langle ab\rangle[ba]
 =-\kappa\langle\lambda\alpha\rangle[\beta\tilde\lambda],
\end{equation}
and absorb the additional mismatch $(|\lambda\rangle+\kappa|\alpha\rangle)[\beta|$ by decomposing its angle spinor in the basis $|1\rangle$, $|n\rangle$. All the other diagrams are regular at $[\beta|=0$ for nonzero $\kappa$, and we evaluate them there. For the three-point vertex $Q^A_{\rm rest}=|P\rangle\chi_P^A$, and contracting $P|\eta]=-|a\rangle[a\eta]-|b\rangle[b\eta]$ with the two forward angle spinors gives
\begin{equation}\label{eq:softmomentum}
 \begin{aligned}
 \langle bP\rangle&=\langle ab\rangle[a\eta],\qquad
 \langle Pa\rangle=\langle ab\rangle[b\eta],\\
 \langle P\Delta\rangle&=\langle Pa\rangle-\langle bP\rangle
 =\langle ab\rangle[\beta\eta].
 \end{aligned}
\end{equation}
The state sums~\eqref{eq:forwardgrassmannweights} then contain at least two powers of $[\beta\eta]$, while the only singular factor is the propagator $1/P^2$, which by~\eqref{eq:regulatornondegenerate} diverges as $1/[\beta\tilde\lambda]$. The soft diagram and its first reference variation therefore vanish as $[\beta|\to0$.

\begin{figure}[htbp]
\centering
\begin{tikzpicture}[x=.72cm,y=.8cm,line width=.7pt,
  vert/.style={circle,draw=cutteal,fill=cutteal!8,minimum size=5.6mm,inner sep=.5pt,font=\footnotesize},
  path/.style={draw=cutteal,line width=1.6pt},
  every node/.style={font=\small}]
 \begin{scope}[shift={(0,0)}]
  \node[vert] (v) at (0,0) {$V_4$};
  \node[vert,minimum size=7mm] (A) at (2.2,0) {$A_n$};
  \draw[cutrust] (-1.5,.65) node[left] {$a$} -- (v);
  \draw[cutrust] (-1.5,-.65) node[left] {$b$} -- (v);
  \draw (v)--(0,-1.0) node[below,inner sep=1pt] {$p_1$};
  \draw (v)--node[above] {$P$}(A);
  \draw (A)--(3.2,.75) node[right,inner sep=1pt] {$p_n$};
  \draw (A)--(3.2,-.75) node[right,inner sep=1pt] {$p_2$};
  \draw (A)--(3.4,0);
  \node at (.9,-1.9) {(a) MHV loop};
 \end{scope}
 \begin{scope}[shift={(6.4,0)}]
  \node[vert] (v) at (0,0) {$V_4$};
  \node[vert] (w1) at (1.7,0) {};
  \node[vert] (w2) at (3.3,0) {};
  \draw[cutrust] (-1.5,.65) node[left] {$a$} -- (v);
  \draw[cutrust] (-1.5,-.65) node[left] {$b$} -- (v);
  \draw (v)--(0,-1.0) node[below,inner sep=1pt] {$p_1$};
  \draw (v)--node[above] {$P$}(w1);
  \draw[path] (w1)--node[above] {$R$}(w2);
  \draw (w1)--(1.4,-1.0) (w1)--(2.0,-1.0);
  \draw (w2)--(4.3,.75) node[right,inner sep=1pt] {$p_n$};
  \draw (w2)--(3.0,-1.0) (w2)--(3.6,-1.0);
  \node at (1.6,-1.9) {(b) general $D$: $-\langle n|R|\eta]$};
 \end{scope}
 \begin{scope}[shift={(14.6,0)}]
  \node[vert] (w1) at (-1.6,0) {};
  \node[vert] (v) at (0,0) {$V_4$};
  \node[vert] (w2) at (1.6,0) {};
  \draw[cutrust] (-.6,1.2) node[above] {$b$} -- (v);
  \draw[cutrust] (.6,1.2) node[above] {$a$} -- (v);
  \draw[path] (w1)--node[below] {$R_1$}(v);
  \draw[path] (v)--node[below] {$R_2$}(w2);
  \draw (w1)--(-2.5,.75) node[left,inner sep=1pt] {$p_1$};
  \draw (w1)--(-1.9,-1.0) (w1)--(-1.3,-1.0);
  \draw (w2)--(2.5,.75) node[right,inner sep=1pt] {$p_n$};
  \draw (w2)--(1.3,-1.0) (w2)--(1.9,-1.0);
  \node at (0,-1.9) {(c) internal line: $\langle\alpha|R|\eta]$};
 \end{scope}
\end{tikzpicture}
\caption{Attachments of the forward legs $a=\widehat L_i$ and $b=-\widehat L_i'$. (a) The external attachment to $p_1$ for an MHV loop: the remaining diagram is the MHV vertex $A_n$. (b) The attachment to $p_1$ for a general remaining diagram $D$; the lines of $D$ separating $p_1$ from $p_n$, such as $R$, are drawn thick. (c) The internal attachment to such a line, which splits it into $R_1$ and $R_2$, with $R_1+R_2=\widehat L_i'-\widehat L_i$. The attachments to $p_n$ are the mirror images of (a) and (b). Below (b) and (c) we give their contributions to~\eqref{eq:combinedkernel}, after extracting the common factor $D/(R^2\langle\lambda\alpha\rangle[\tilde\lambda\eta])$; the mirror image of (b) contributes $-\langle1|R|\eta]$.}
\label{fig:attachments}
\end{figure}
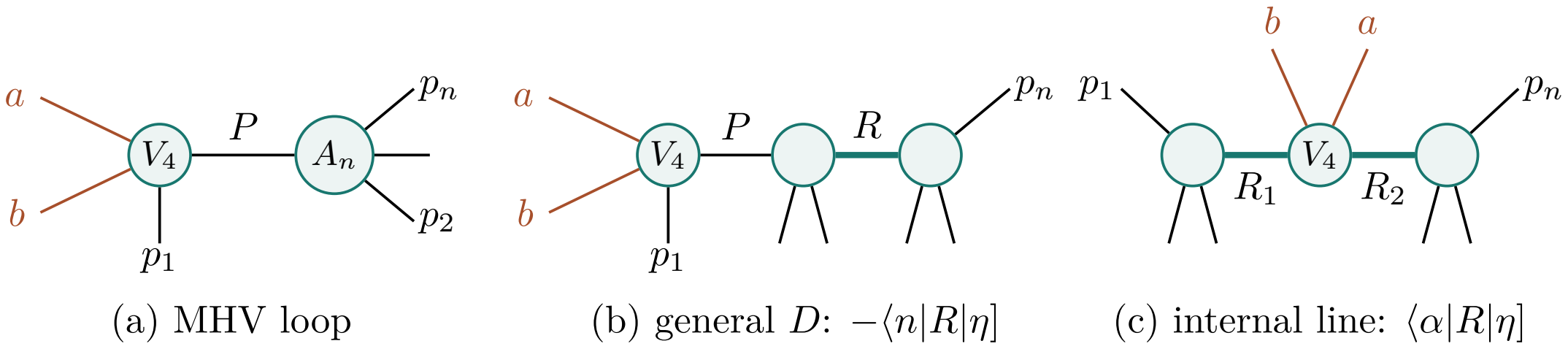

\paragraph{(c) External attachment.}
The vertex of the forward pair has one external leg, which is $p_1$ or $p_n$ since the forward legs lie between these two in the colour ordering. In the attachment to $p_1$ of Figure~\ref{fig:forwardcases}(c) the forward legs and $p_1$ sit on a four-point vertex, joined by the propagator $1/P^2$ to the remaining diagram $D$, which for an MHV loop is the $n$-point MHV vertex, as in Figure~\ref{fig:attachments}(a). By~\eqref{eq:forwardregulator} and~\eqref{eq:mismatch} the propagator carries $P=-p_1+\kappa|n\rangle[\tilde\lambda|$, so that
\begin{equation}\label{eq:rightlink}
 P|\eta]=-[1\eta](|1\rangle-x|n\rangle),\qquad
 x\coloneqq\kappa\frac{[\tilde\lambda\eta]}{[1\eta]},\qquad
 P^2=-\kappa\langle1n\rangle[\tilde\lambda1].
\end{equation}
By homogeneity we can use $-|s\rangle$, with $|s\rangle\coloneqq|1\rangle-x|n\rangle$, as the spinor of the link on the local four-point vertex. In the cyclic order $(a,b,1,-s)$ the two small brackets are $\langle ab\rangle=-\kappa\langle\lambda\alpha\rangle$ and $\langle1\,{-s}\rangle=x\langle1n\rangle$. At $x=0$ the product $XY$ in~\eqref{eq:chiralweight} is $\langle1a\rangle\langle1b\rangle$, for either choice of the negative-helicity leg, and cancels the two remaining cyclic brackets $\langle b1\rangle\langle{-s}\,a\rangle$, while $(X+Y)^2=\kappa^2\langle1\alpha\rangle^2=\kappa^2\langle1n\rangle^2$. Including the propagator~\eqref{eq:rightlink}, we find
\begin{equation}\label{eq:rightattachment}
 \frac{W_\chi}
 {\langle ab\rangle\langle b1\rangle\langle1\,{-s}\rangle
  \langle{-s}\,a\rangle P^2}
 =\frac{1+O(x)}{x\langle\lambda\alpha\rangle[\tilde\lambda1]} .
\end{equation}
All coefficients in the expansion in $x$ are independent of $\eta$, since the reference spinor enters the normalised vertex only through $|s\rangle$. The same is true of the remaining vertex, which is the MHV vertex $A_n$ with $|1\rangle$ replaced by $|s\rangle$. Denoting it by $A_n(x)$, so that $A_n(0)=A_n$ is the tree amplitude, the chiral part of the attachment to $p_1$ is
\begin{equation}\label{eq:mhvrightsum}
 E_1^\chi=\frac{1+O(x)}{x\langle\lambda\alpha\rangle[\tilde\lambda1]}\,A_n(x) .
\end{equation}
It depends on $\eta$ only through $x$, and expanding in $x$ we find a pole $A_n/(x\langle\lambda\alpha\rangle[\tilde\lambda1])$, a constant which is independent of $\eta$, and terms which vanish with $\kappa$. The mirror attachment to $p_n$ is treated in the same way, with the cyclic order $(a,b,-s',n)$, where $|s'\rangle\coloneqq|n\rangle-x'|1\rangle$ and $x'\coloneqq\kappa[\tilde\lambda\eta]/[n\eta]$. Now $\langle{-s'}\,n\rangle=x'\langle1n\rangle$ and $P^2=\kappa\langle1n\rangle[\tilde\lambda n]$, so that $[\tilde\lambda1]$ is replaced by $[n\tilde\lambda]$ in the pole. Adding the two pole terms and using the Schouten identity gives
\begin{equation}\label{eq:rightvariation2}
 \frac{A_n}{\kappa\langle\lambda\alpha\rangle[\tilde\lambda\eta]}
 \left(\frac{[1\eta]}{[\tilde\lambda1]}
       +\frac{[n\eta]}{[n\tilde\lambda]}\right)
 =\frac{A_n[1n]}{\kappa\langle\lambda\alpha\rangle
                      [\tilde\lambda1][\tilde\lambda n]} .
\end{equation}
This is the pole in the regulator of Table~\ref{tab:missing}: it does not vanish, but it is independent of the reference spinor and does not contribute to the variation. Since all the other contributions are independent of $\eta$ or vanish with $\kappa$, this proves~\eqref{eq:lessforwardidentity} for MHV loops with external gluons.

\subsection{Beyond MHV}\label{app:beyondmhv}

For a general amplitude the remaining diagram $D$ of Figure~\ref{fig:forwardcases}(c) is any $n$-point tree-level MHV diagram, as in Figure~\ref{fig:attachments}(b). The regular attachments, in which the vertex of the forward pair has five or more legs, and the soft attachments vanish as before. The remaining diagram in the external attachment now has internal lines, to which the forward legs can also be attached.

\paragraph{(c) External attachments.}
The local factor~\eqref{eq:rightattachment} is unchanged, and since it has a pole at $x=0$, we need the remaining diagram to first order in $\kappa$. Compared with the original kinematics, the momentum $\kappa|n\rangle[\tilde\lambda|$ has been moved from leg 1 to leg $n$: leg 1 enters $D$ with the off-shell momentum $-P=p_1-\kappa|n\rangle[\tilde\lambda|$, while by~\eqref{eq:mismatch} leg $n$ has momentum $p_n+\kappa|n\rangle[\tilde\lambda|$. We decompose
\begin{equation}\label{eq:ydecomposition}
 [\tilde\lambda|=\frac{[\tilde\lambda\eta]}{[1\eta]}[1|+\gamma[\eta|,
 \qquad \gamma\coloneqq\frac{[\tilde\lambda1]}{[\eta1]},
\end{equation}
so that $\kappa|n\rangle[\tilde\lambda|=x|n\rangle[1|+\kappa\gamma|n\rangle[\eta|$, and consider the two terms in turn. The first keeps both legs on shell, with
\begin{equation}\label{eq:bcfwshift}
 |1\rangle\to|1\rangle-x|n\rangle,\qquad
 [n|\to[n|+x[1| ,
\end{equation}
which is a BCFW shift~\cite{BCFW} with parameter $x$, and the shifted spinor of leg 1 is the spinor $|s\rangle$ of the link. We write $D(x)$ and $A_n(x)$ for the remaining diagram and the tree amplitude at these shifted momenta, which for an MHV loop agrees with the definition above. By~\eqref{eq:treeexpansion} we have $\sum_DD(x)=A_n(x)$, which at fixed $x$ does not depend on $\eta$. The second term is proportional to $[\eta|$ and changes none of the CSW spinors. Its only effect is on the propagators of the internal lines $R$ of $D$ which separate $p_1$ from $p_n$, drawn thick in Figure~\ref{fig:attachments}(b). Orienting $R$ towards the $p_1$ side, it is displaced by $-\kappa\gamma|n\rangle[\eta|$, which adds $-\kappa\gamma\langle n|R|\eta]$ to the inverse propagator $R^2$. Expanding these propagators to first order in $\kappa$, we obtain
\begin{equation}\label{eq:generalrightsum}
 \sum_D E_1^\chi(D)=
 \frac{1+O(x)}{x\langle\lambda\alpha\rangle[\tilde\lambda1]}
 \left[A_n(x)+\kappa\gamma\sum_D D\sum_R
       \frac{\langle n|R|\eta]}{R^2}+O(\kappa^2)\right].
\end{equation}
The term proportional to $A_n(x)$ has the form~\eqref{eq:mhvrightsum}, with $A_n(x)$ the shifted tree amplitude, and together with its mirror it gives again the pole~\eqref{eq:rightvariation2} and a constant which is independent of $\eta$. The second term in the square brackets is new and depends on $\eta$.

\paragraph{(d) Internal attachments.}
Let $R$ be an internal line of $D$, which joins two parts $D_1$ and $D_2$ of the diagram. In an internal attachment the forward legs sit on a four-point vertex inserted on $R$, which is thereby split into two lines $R_1$ and $R_2$, as in Figure~\ref{fig:forwardcases}(d) and Figure~\ref{fig:attachments}(c). Since the forward legs lie between $p_n$ and $p_1$ in the colour ordering, this is possible only if $R$ separates $p_1$ from $p_n$, and these are the lines whose propagators appear in~\eqref{eq:generalrightsum}. The internal attachments cancel the second term of~\eqref{eq:generalrightsum} and of its mirror, separately for each $D$ and each such $R$. There are three contributions, and from each of them we extract the common factor $D/(R^2\langle\lambda\alpha\rangle[\tilde\lambda\eta])$. In the attachment to $p_1$, the second term of~\eqref{eq:generalrightsum} gives $-\langle n|R|\eta]$, since $\kappa\gamma/x=-[\tilde\lambda1]/[\tilde\lambda\eta]$. The attachment to $p_n$ gives $-\langle1|R|\eta]$ in the same way, since both the displacement of $R$ and the sign of the local factor are reversed. In the attachment to $R$ itself we take $R_1$ on the side of $p_1$ and write $|r\rangle\coloneqq R_1|\eta]$. Since $R_1+R_2=\kappa|\alpha\rangle[\tilde\lambda|$ by~\eqref{eq:forwardregulator}, we have $R_2|\eta]=-|r\rangle+\kappa|\alpha\rangle[\tilde\lambda\eta]$, so that the two small brackets in the cyclic order $(a,b,R_1,R_2)$ are $\langle ab\rangle$ and $\langle R_1R_2\rangle=\kappa\langle r\alpha\rangle[\tilde\lambda\eta]$. As in~\eqref{eq:rightattachment}, $XY$ cancels the other two cyclic brackets at leading order, while $(X+Y)^2=\kappa^2\langle r\alpha\rangle^2$. Dividing by the two small brackets and taking $\kappa\to0$ gives $\langle\alpha|R|\eta]/(\langle\lambda\alpha\rangle[\tilde\lambda\eta])$, and the additional propagator supplies $1/R^2$. Since $|\alpha\rangle=|1\rangle+|n\rangle$, the three contributions cancel,
\begin{equation}\label{eq:combinedkernel}
 \frac{D}{R^2\langle\lambda\alpha\rangle[\tilde\lambda\eta]}
  \big(\langle\alpha|R|\eta]-\langle n|R|\eta]-\langle1|R|\eta]\big)=0 .
\end{equation}

Together with~\eqref{eq:rightvariation2} and the attachments which vanish separately, the cancellation~\eqref{eq:combinedkernel} proves~\eqref{eq:lessforwardidentity} for the gluon components.

\subsection{Other external states and numerical checks}\label{app:otherstates}

So far the external states were gluons, and for other external states the only change is in the Grassmann factors~\eqref{eq:oneindexforward} of the four-point vertex, which we now keep before extracting components. For the attachment to leg 1, $\langle1\alpha\rangle=\langle1n\rangle$ and $\langle s\alpha\rangle=(1+x)\langle1n\rangle$ by~\eqref{eq:forwardregulator}, so that for each retained index the factor in~\eqref{eq:oneindexforward} is proportional to $\chi_1-(1+x)\chi_P$, and sewing sets $\chi_P=\chi_1/(1+x)$. The state on leg 1 is passed on to the remaining diagram, and an external component of Grassmann degree $d$ differs in its local factor from the gluon of the same superfield, of degree $d_g$, by
\begin{equation}\label{eq:componentfactor}
 (1+x)^{d_g-d}=1+x(d_g-d)+O(x^2).
\end{equation}
The pole in~\eqref{eq:generalrightsum} is unchanged, and the term linear in $x$ adds a multiple of the corresponding tree amplitude which is independent of $\eta$. The mirror attachment follows by exchanging $1$ and $n$. On an internal line $\langle R_2\alpha\rangle=-\langle R_1\alpha\rangle$ exactly, so that the factor in~\eqref{eq:oneindexforward} identifies the two Grassmann variables on the line, and the cancellation~\eqref{eq:combinedkernel} holds for any external states.

We have checked the vanishing of the variation of the opened sum numerically against the complete regulated tree, with both the angle and the square spinors of the forward legs separated, for MHV loops with $n\le6$ and NMHV loops with $n=5,6$, including external gluinos in $\mathcal N=1$. The complete integrand is also reference independent numerically, to relative accuracy $10^{-12}$, for gluon components in MHV amplitudes with $4\le n\le7$ and NMHV amplitudes with $n=6,7$.

\section{Details of the two-mass easy box calculation}\label{app:details}

In this appendix we derive the Feynman-parameter representation~\eqref{eq:boxparams} of the box function, and fix the normalisation and sign of the cuts~\eqref{eq:cut}.

\subsection{The Feynman-parameter integral}

We obtain the two-parameter representation~\eqref{eq:boxparams} from the standard four-parameter one, following the Feynman-parameter representation of box integrals in~\cite{Bern:1993kr,DN}. Let $\alpha_1,\ldots,\alpha_4$ be the Feynman parameters of the four propagators of the box in Figure~\ref{fig:fourcuts}, with $[\dd\alpha_i]\coloneqq\prod_{i=1}^4\dd\alpha_i\,\delta(1-\sum_i\alpha_i)$, and define
\begin{equation}\label{eq:fourparameterpolynomial}
\begin{aligned}
 \mathcal V&\coloneqq s_z\alpha_1\alpha_3+t_z\alpha_2\alpha_4
        +P_z^2\alpha_2\alpha_3+Q_z^2\alpha_1\alpha_4,\\
 r_\Gamma&\coloneqq\frac{\Gamma(1+\eps)\Gamma^2(1-\eps)}{\Gamma(1-2\eps)}.
\end{aligned}
\end{equation}
The scalar integral of~\cite{Bern:1993kr}, with the box-function normalisation used here, gives
\begin{equation}\label{eq:fourparams}
 F(z)=\frac{D_z\Gamma(2+\eps)}{2r_\Gamma}
          \int[\dd\alpha_i]\,[-\mathcal V]^{-2-\eps}.
\end{equation}
For real physical invariants the denominator has the Feynman prescription $-\mathcal V-i\varepsilon$; at complex $z$ we use its analytic continuation from the Euclidean region, as in Section~\ref{sec:reconstruct}. The change of variables
\begin{equation}\label{eq:parameterchange}
\begin{aligned}
 \alpha_1&=\lambda\alpha,&\alpha_2&=\lambda(1-\alpha),\\
 \alpha_3&=(1-\lambda)(1-\beta),&\alpha_4&=(1-\lambda)\beta
\end{aligned}
\end{equation}
has Jacobian $\lambda(1-\lambda)$ and gives $\mathcal V=\lambda(1-\lambda)V_z$, with $V_z$ the polynomial in~\eqref{eq:V}. The $\lambda$ integral is $B(-\eps,-\eps)$, and
\begin{equation}\label{eq:parameterprefactor}
 \frac{\Gamma(2+\eps)}{2r_\Gamma}B(-\eps,-\eps)
 =-\frac{1+\eps}{\eps},
\end{equation}
which gives~\eqref{eq:boxparams}.

\subsection{The cut normalisation}

Here we fix the normalisation and sign of the cuts~\eqref{eq:cut}, and show that $a_z<0$. Each cut in Figure~\ref{fig:fourcuts} is a two-particle phase-space integral. We use the phase-space normalisation in Appendix~B of~\cite{BST} and the unexpanded angular integral of~\cite{vN,BKNS}, initially evaluated for $\operatorname{Re}\eps<0$. After including the box numerator, set $\xi\coloneqq-a_zx_k(z)/(1-a_zx_k(z))$. The transformation
\begin{equation}\label{eq:angulartransformation}
 (1-\xi)^{-\eps}\hF(-\eps,-\eps;1-\eps;\xi)
 =h\!\left(-\frac{\xi}{1-\xi}\right)
\end{equation}
then gives~\eqref{eq:cut}. We take the value of the box at $x_k+i\varepsilon$ minus its value at $x_k-i\varepsilon$, keeping the other three invariants fixed and negative. Other open channels introduce no additional angular poles, since the uncut propagators retain their two collinear zeros and their energy signs.

To check the branch of $h$, decompose $P_z$ into components along $p$, $q$ and their transverse plane,
\begin{equation}\label{eq:transverse}
\begin{aligned}
 P_{\perp,z}&\coloneqq P_z-\frac{P_z\cdot q}{p\cdot q}p
                  -\frac{P_z\cdot p}{p\cdot q}q,\\
 D_z&=uP_{\perp,z}^{\,2},\qquad a_z=\frac{1}{P_{\perp,z}^{\,2}}<0,
\end{aligned}
\end{equation}
where the sign follows because the transverse plane is spacelike. For generic real $\eta$, $P_{\perp,z}$ does not vanish at real $z$, so $a_zx_k(z)<0$ in every open channel and $h$ has no extra branch cut there. Exceptional choices are reached after combining the four contributions.

A shift along $p$ or $q$ leaves $P_{\perp,z}$ unchanged, and therefore leaves $D_z$ and $a_z$ constant. This is the numerator invariance in (2.17)--(2.18) of~\cite{BST} and (4.16)--(4.17) of~\cite{BST2}.

\clearpage
\phantomsection

\end{document}